# Course chapter on the EM algorithm and variance components for graduate students in biostatistics

Jean-Louis Foulley

IMAG-UMR 5149, Université de Montpellier 34090 Montpellier -France

**Abstract**

The object of this chapter is part of building a synthetic approach of the basic theory underlying mixed models, to review some of the latest advanced techniques in this field, and to illustrate those results by applications to real data, especially in the domain of biostatistics. A key aspect of mixed model methodology lies in Variance component modelling & estimation for which the EM algorithm due to its ubiquity and simplicity is especially well fitted as a computation tool. A first part presents the general features of the EM algorithm i.e. a technique of Estimation and of Maximization with its basic property of convergence. The different variants of the algorithm are briefly reviewed in relation to their aim of improving or at least facilitating either the E step or the M step or both. The second part deals more specifically with variance components with focus on ML and REML estimators and in connection with the Henderson Mixed Model Equations, and with a complement on heterogenous variances. Most of the mathematical development recourses to matrix algebra and kindred methodology following the Henderson approach of linear models which is familiar to the quantitative and applied geneticists.

Key-words: Mixed Models; EM algorithm; Variance components; ML, REML estimation

# EM ALGORITHM AND VARIANCE COMPONENTS

Contents

# Introduction

The linear mixed model is a prime application for the EM algorithm. A specific section was already devoted to it in the "Examples" chapter (§4.4, pages 17-18), of the seminal 1977 article by Dempster, Laird, and Rubin (referred later on as DLR) and this trend has continued since (Laird, 1982; Laird and Ware, 1982; Laird, Laird et al, 1987; Meng and van Dyk, 1998; van Dyk, 2000, Lange and Zhou, 2022). Special mention should be made of the animal breeding field, which has contributed significantly to the success of the EM algorithm in this area through the sheer number of its publications (see Meng and van Dyk, 1997). In fact, as previously mentioned, Henderson anticipated EM as early as 1973 by proposing an algorithm for calculating ML estimates of the variance components of a linear mixed model. By its very nature, the linear model offers a typical illustration of the expanded concept of missing data.

But the EM algorithm has a much broader scope. It is indeed an algorithm that allows us to obtain maximum likelihood estimates in models where missing data appear or which can be formalized as such. EM is based on the concept of missing data, which extends the classical definition of missing data (observations initially planned but not carried out) to the case of random variables in any theoretical model generating these same observations.

Beyond its intrinsic qualities of generality, stability and simplicity which explain its success as an algorithm, EM goes beyond this strictly numerical framework to become an integral part of the statistical way of thinking as illustrated by its links with so-called data augmentation techniques (Tanner and Wong, 1987; Van Dyk and Meng, 2001), with the concept of hidden or auxiliary variables and the methods of Monte Carlo simulation by Markov chains (Robert and Casella, 1999) and more generally to the MM minorization-maximisation principle relaxing any reference to the concept of missing data (Lange & Zhou,2022).

In this context, it seemed useful to us to devote an entire chapter to it and to include both a development in the field of calculating ML and REML estimates of variance components, but also, beforehand, a general theoretical presentation of the algorithm, its properties and its main variants.

# 1. Theory

Before formally defining the algorithm and its two steps E "Expectation " & M "Maximization ", we will first show, through a simple example, how we can empirically grasp the basic principles of EM, then we will establish, from the rules of differential calculus, an elementary theoretical result the reading of which immediately leads to the formulation of the algorithm.

## 11. Example

This relates to the estimation of allele frequencies at the human ABO blood group locus, which is a classic problem in statistical genetics (Rao, 1973; Weir, 1996). This is an autosomal locus with three alleles: A, B, and O. The latter is recessive to the first two, which are codominant. Therefore, we observe the phenotypes [A] (genotypes AA and AO), [B] (genotypes BB and BO), [AB] (genotype AA), and [O] (genotype OO). Under the assumption of a large panmictic population in Hardy-Weinberg equilibrium, the frequencies of genotypes AA, AO, BB, BO, and OO are respectively $p^2$, $2pr$, $q^2$, $2qr$ and, $r^2$ if we denote by $p$, $q$ and $r$ the frequencies of alleles A, B, and O respectively. The maximum likelihood estimation of these frequencies can be approached classically by expressing the log likelihood of the data and its first and second derivatives with respect to the parameters.

Let $\mathrm{L}(\boldsymbol{\phi}; \mathbf{y}) = \ln \mathrm{p}(\mathbf{y} | \boldsymbol{\phi})$ be $\mathbf{y} = (y_A, y_B, y_{AB}, y_O)'$ the vector of observed numbers of the different phenotypes, $\boldsymbol{\Pi} = (\pi_A, \pi_B, \pi_{AB}, \pi_0)'$ the corresponding vector of their probabilities, and $\boldsymbol{\phi} = (p, q, r)'$ the vector of parameters, which reduces to $\boldsymbol{\phi} = (p, q)'$ since $p + q + r = 1$. As this is a typical multinomial sample, L can be written

$$\mathrm{L} = \sum_{j=1}^{4} y_j \ln \pi_j + Cste \tag{4.1}$$

Or $\pi_j$ is the jth element of . $\boldsymbol{\Pi} = (\pi_A, \pi_B, \pi_{AB}, \pi_0)'$

From this, we derive the expressions of the scores. $\mathbf{S} = \{s_k = \partial \mathrm{L} / \partial \phi_k\}$

$$s_k = \sum_{j=1}^{4} \frac{y_j}{\pi_j} \frac{\partial \pi_j}{\partial \phi_k} \tag{4.2}$$

and elements of Fisher's information matrix $\mathbf{I} = \{I_{kl}\} = \mathrm{E}\left(-\frac{\partial \mathrm{L}}{\partial \boldsymbol{\phi} \partial \boldsymbol{\phi}'}\right)$

$$I_{kl} = y_{+} \sum_{j=1}^{4} \frac{1}{\pi_j} \frac{\partial \pi_j}{\partial \phi_k} \frac{\partial \pi_j}{\partial \phi_l} \tag{4.3}$$

Or $N = \sum_{j=1}^{4} y_j$.

Since the $\pi_j$ are not elementary functions of the parameters $p$ and $q$, the expressions for $s_k$ and $I_{kl}$ are not immediate and obtaining them proves somewhat tedious.

Conversely, things become much simpler if we assume that all genotypes are observed. Denoting by $x_k$ the number of individuals of genotype $k$, the ML estimators of $p$ and $q$ are classically obtained from the frequencies of genes A and B in the sample, i.e.:

$$p' = \left(2x_{AA} + x_{AB} + x_{AO}\right)/2N \; ; \; q' = \left(2x_{BB} + x_{AB} + x_{BO}\right)/2N \tag{4.4}$$

with $x_{AB} = y_{AB}$.

It is natural to replace the missing observations in these expressions $x_{AA}$, $x_{AO}$ and $x_{BB}$, $x_{BO}$ with predictions of them taking into account the observations made ( $\mathbf{y}$ ) and the model adopted (Hardy-Weinberg equilibrium), i.e. $x_{AA}^{\#} = \dfrac{p^2}{p^2 + 2pr} y_A$ and $x_{AO}^{\#} = \dfrac{2pr}{p^2 + 2pr} y_A$ or after simplification:

$$x_{AA}^{\#} = \frac{p}{p + 2r} y_A \; ; \; x_{AO}^{\#} = \frac{2r}{p + 2r} y_A . \tag{4.5}$$

We proceed similarly by symmetry for $x_{BB}$ and $x_{BO}$. Substituting these quantities into (4.4), we obtain the following estimates:

$$p'' = \left(2x_{AA}^{\#} + y_{AB} + x_{AO}^{\#}\right)/2N \; ; \; q'' = \left(2x_{BB}^{\#} + y_{AB} + x_{BO}^{\#}\right)/2N \tag{4.6}$$

Since the predictions in (4.5) depend on the parameter values, the process will be applied iteratively: the updated parameter values in (4.6) will be used to update the predictions for the "missing " observations in (4.5), and these are then used again in (4.6) to obtain new parameter estimates, and so on. In this way, we have constructed an iterative algorithm with two steps:

- 1) prediction of missing data based on current parameter values and observations;
- 2) estimation of parameters based on updated predictions and observations,

and which foreshadow to the letter respectively steps E and M of the DLR algorithm.

This reasoning can be illustrated with the following example: $y_A = 179$ The maximum likelihood estimates obtained directly are $\hat{p} = 0.251560$, $y_B = 35$, $y_{AB} = 6$ and $y_O = 202$. The results of the EM algorithm are shown in Table IV-1. Convergence occurs in a few iterations $\hat{r} = 0.698428$, $\hat{p} = 0.251560$ even for starting values very far from the solution.

Table IV-1. Example of EM sequences in the calculation of ML estimates of gene frequencies $p, q$ and $r$ A, B and O alleles

| Iteration | p | q | r |
| --- | --- | --- | --- |
| | | Equal initial values | |
| 0 | 0.33333333 | 0.33333333 | 0.33333333 |
| 1 | 0.28988942 | 0.06240126 | 0.64770932 |
| 2 | 0.25797623 | 0.05048400 | 0.69153977 |
| 3 | 0.25253442 | 0.05003857 | 0.69742702 |
| 4 | 0.25170567 | 0.05001433 | 0.69827999 |
| 5 | 0.25158173 | 0.05001197 | 0.69840630 |
| 6 | 0.25156326 | 0.05001165 | 0.69842509 |
| 7 | 0.25156051 | 0.05001161 | 0.69842788 |
| 8 | 0.25156010 | 0.05001160 | 0.69842830 |
| 9 | 0.25156004 | 0.05001160 | 0.69842836 |
| | | Any initial values | |
| 0 | 0.92000000 | 0.07000000 | 0.01000000 |
| 1 | 0.42676717 | 0.08083202 | 0.49240082 |
| 2 | 0.28331520 | 0.05172378 | 0.66496102 |
| 3 | 0.25644053 | 0.05002489 | 0.69768439 |
| 5 | 0.25166896 | 0.05001344 | 0.69831761 |
| 6 | 0.25157625 | 0.05001187 | 0.69841188 |
| 7 | 0.25156244 | 0.05001164 | 0.69842592 |
| 8 | 0.25156039 | 0.05001160 | 0.69842801 |
| 9 | 0.25156009 | 0.05001160 | 0.69842832 |
| 10 | 0.25156004 | 0.05001160 | 0.69842837 |

## 12. Preliminary result

Let $\mathbf{y}$ be a random variable $(N \text{ x} 1)$ whose density $\mathrm{g}(\mathbf{y} | \boldsymbol{\phi})$ depends on the parameter vector $\boldsymbol{\phi} \in \Phi$ and $\mathbf{z}$ be a vector of auxiliary random variables, referred to as missing data [1], and have $\mathbf{y}$ a

[1] or latent or additional depending on the circumstances and the authors

joint density $\mathrm{f}\left(\mathbf{y},\mathbf{z}|\boldsymbol{\phi}\right)$ that also depends on $\boldsymbol{\phi}$. Under these very general conditions, we can establish the following result (see Appendix IV-A):

$$\boxed{\frac{\partial \ln \mathrm{g}\left(\mathbf{y}|\boldsymbol{\phi}\right)}{\partial \boldsymbol{\phi}} = \mathrm{E}_C\left[\frac{\partial \ln \mathrm{f}\left(\mathbf{y},\mathbf{z}|\boldsymbol{\phi}\right)}{\partial \boldsymbol{\phi}}\right]}, \tag{4.7}$$

which simply translates the fact that the derivative of the log likelihood $\mathrm{L}(\boldsymbol{\phi};\mathbf{y}) = \ln \mathrm{g}\left(\mathbf{y}|\boldsymbol{\phi}\right)$ of $\boldsymbol{\phi}$ based on $\mathbf{y}$ with respect to the parameter is the conditional expectation of the derivative of the log likelihood $\mathrm{L}(\boldsymbol{\phi};\mathbf{x}) = \ln \mathrm{f}\left(\mathbf{x}|\boldsymbol{\phi}\right)$ of the so-called augmented data $\mathbf{x} = \left(\mathbf{y}',\mathbf{z}'\right)'$); this expectation, denoted $\mathrm{E}_C\left(.\right)$, is taken with respect to the distribution of the additional data knowing the observed data $\mathbf{y}$ and the parameter $\boldsymbol{\phi}$.the equation using an iterative process:

$$\frac{\partial \mathrm{L}(\boldsymbol{\phi};\mathbf{y})}{\partial \boldsymbol{\phi}} = \mathbf{0} \tag{4.8}$$

as is classically done to obtain maximum likelihood estimates.

Incidentally, as pointed out by Efron (1977) in the discussion of DLR’s 1977, the key identity (4.7) was already in Fisher (1925).

We therefore have at iteration [t] a current value $\boldsymbol{\phi}^{[t]}$ of the parameter; if we call upon the previous result in (4.7), we will look for the conditional expectation of $\partial\left[\ln \mathrm{f}\left(\mathbf{y},\mathbf{z}|\boldsymbol{\phi}\right)\right]/\partial\boldsymbol{\phi}$ with respect to the density of $\mathbf{z}|\mathbf{y},\boldsymbol{\phi}=\boldsymbol{\phi}^{[t]}$ which we denote $\mathrm{E}_C^{[t]}\left[\dfrac{\partial \ln \mathrm{f}\left(\mathbf{y},\mathbf{z}|\boldsymbol{\phi}\right)}{\partial \boldsymbol{\phi}}\right]$.

This expectation is written:

$$\mathrm{E}_C^{[t]}\left[\frac{\partial \ln \mathrm{f}\left(\mathbf{y},\mathbf{z}|\boldsymbol{\phi}\right)}{\partial \boldsymbol{\phi}}\right] = \int_{\mathsf{Z}} \frac{\partial \ln \mathrm{f}\left(\mathbf{y},\mathbf{z}|\boldsymbol{\phi}\right)}{\partial \boldsymbol{\phi}} \mathrm{h}\left(\mathbf{z}|\mathbf{y},\boldsymbol{\phi}=\boldsymbol{\phi}^{[t]}\right) d\mathbf{z}$$

$\mathsf{Z}$ denotes the sampling space of $\mathbf{z}$. This detail will be omitted hereafter to simplify the notation, the integration domain being implicitly specified by the corresponding differential symbol under the summation sign, here $d\mathbf{z}$.

Since $\mathrm{h}\left(\mathbf{z}|\mathbf{y},\boldsymbol{\phi}=\boldsymbol{\phi}^{[t]}\right)$ does not depend on $\boldsymbol{\phi}$, we can take out the differentiation operator

$$\boxed{\mathrm{E}_C^{[t]}\left[\frac{\partial \ln \mathrm{f}\left(\mathbf{y},\mathbf{z}|\boldsymbol{\phi}\right)}{\partial \boldsymbol{\phi}}\right] = \frac{\partial}{\partial \boldsymbol{\phi}}\left\{\mathrm{E}_C^{[t]}\left[\ln \mathrm{f}\left(\mathbf{y},\mathbf{z}|\boldsymbol{\phi}\right)\right]\right\}}, \tag{4.9}$$

The iterative solution of (4.9) can therefore be reduced to that of the equation:

$$\frac{\partial}{\partial \boldsymbol{\phi}} \left\{ \mathrm{E}_C^{[t]} \left[ \ln \mathrm{f}\left(\mathbf{y}, \mathbf{z} | \boldsymbol{\phi}\right) \right] \right\} = \mathbf{0} \tag{4.10}$$

as mentioned by Foulley (1993) to interpret the difference between ML and REML. In fact, simply reading this equation foreshadows the description of the EM algorithm and its two steps.

The term $\ln \mathrm{f}\left(\mathbf{y}, \mathbf{z} | \boldsymbol{\phi}\right)$ represents the log likelihood of the augmented data (called "complete " in the DLR terminology). $\mathrm{E}_C^{[t]}\left[\ln \mathrm{f}\left(\mathbf{y}, \mathbf{z} | \boldsymbol{\phi}\right)\right]$ denotes the conditional expectation of this log-likelihood with respect to the density of the additional $\mathbf{z}$ (or "missing " according to DLR) data, given the observed $\mathbf{y}$ (or "incomplete " according to DLR) data and the current value $\boldsymbol{\phi}^{[t]}$ of the parameter. It is therefore a function of $\mathbf{y}$ and $\boldsymbol{\phi}^{[t]}$ the parameter, $\boldsymbol{\phi}$ which DLR denotes $\mathrm{Q}(\boldsymbol{\phi}; \boldsymbol{\phi}^{[t]})$, and its establishment corresponds precisely to step E (called "Expectation ") of the algorithm. The zeroing of its first derivative corresponds to the $\frac{\partial}{\partial \boldsymbol{\phi}}\left[\mathrm{Q}(\boldsymbol{\phi}; \boldsymbol{\phi}^{[t]})\right] = 0$ extremum search phase: this is step M, "Maximization, " of the algorithm.

## 13. Algorithm formulation

In the DLR presentation, incomplete data, represented by the random variable $\mathbf{y}$ with density $\mathrm{g}(\mathbf{y} | \boldsymbol{\phi})$ are contrasted with complete data, $\mathbf{x} = \left(\mathbf{y}', \mathbf{z}'\right)'$ formed by the concatenation of incomplete $\mathbf{y}$ and missing data, $\mathbf{z}$ and with density $\mathrm{f}(\mathbf{x} | \boldsymbol{\phi})$. The random variables $\mathbf{x}$ and $\mathbf{y}$ correspond respectively to the sampling spaces $\mathcal{X}$ and, $\mathcal{Y}$ which are linked by a mapping from $\mathcal{X}$ to $\mathcal{Y}$. Since we do not observe $\mathbf{x} \in \mathcal{X}$ but only $\mathbf{y} = \mathbf{y}\left(\mathbf{x}\right) \in \mathcal{Y}$, we can generally specify the relationship between the two types of variables (complete and incomplete) by (Dempster et al.,1977):

$$\mathrm{g}(\mathbf{y} | \boldsymbol{\phi}) = \int_{\mathcal{X}_y} \mathrm{f}(\mathbf{x} | \boldsymbol{\phi}) \, \mathrm{d}\,\mathbf{x} \tag{4.11}$$

Actually $\mathcal{X}_y$ is an observable subspace of $\mathcal{X}$ defined by the equation $\mathbf{y} = \mathbf{y}\left(\mathbf{x}\right)$ (called the antecedent space of $\mathcal{Y}$ ), i.e.

$$\mathcal{X}_y = \left\{ \mathbf{x} \in \mathcal{X} ; \mathbf{y} = \mathbf{y}\left(\mathbf{x}\right) \right\} \subset \mathcal{X} \tag{4.12}$$

To illustrate this somewhat abstract concept, we can take the example of the simplest so-called "animal " model used by quantitative geneticists: $\mathbf{y} = \mu 1 + \mathbf{a} + \mathbf{e}$ where $\mathbf{a} = \{a_i\} \sim \left(0, \mathbf{A}\sigma_a^2\right)$ ($\mathbf{A}$ kinship matrix) corresponds to additive genetic effects and $\mathbf{e} = \{e_i\} \sim \left(0, \mathbf{I}\sigma_e^2\right)$ non-additive genetic effects and background noise. In this case, we can define the complete data directly by $\mathbf{x} = (\mathbf{a}', \mathbf{e}')'$ and we have $\mathrm{g}(\mathbf{y} | \mu, \sigma_a^2, \sigma_e^2) = \int_{\mathcal{X}_y} \mathrm{f}(\mathbf{a}, \mathbf{e} | \mu, \sigma_a^2, \sigma_e^2) \mathrm{d}\mathbf{a}\, \mathrm{d}\mathbf{e}$

with $\mathcal{X}_y = \{\mathcal{X}; \mathbf{a} + \mathbf{e} = \mathbf{y} - \mathbf{1}\mu\}$. We can also, more conventionally, define the complete data in the form $\mathbf{x} = (\mathbf{y}', \mathbf{a}')'$ or $\mathbf{x} = (\mathbf{y}', \mathbf{e}')'$.

In its general sense, the EM algorithm is defined by the following two phases:

**1) Phase E, also known as "Expectation "**

Given the current value of the parameter $\boldsymbol{\phi}^{[t]}$ at iteration [t], phase E consists of specifying the function:

$$\mathrm{Q}(\boldsymbol{\phi}; \boldsymbol{\phi}^{[t]}) = \mathrm{E}_C^{[t]}\left[\mathrm{L}(\boldsymbol{\phi}; \mathbf{x})\right] \tag{4.13}$$

Under the specification $\mathbf{x} = (\mathbf{y}', \mathbf{z}')'$, $\mathrm{Q}(\boldsymbol{\phi}; \boldsymbol{\phi}^{[t]})$ is the conditional expectation of the log likelihood of the complete data with respect to the distribution of the missing data, $\mathbf{z}$ given the incomplete data $\mathbf{y}$ and the current value $\boldsymbol{\phi}^{[t]}$ of the parameter.

$$\mathrm{Q}(\boldsymbol{\phi}; \boldsymbol{\phi}^{[t]}) = \int \mathrm{L}(\boldsymbol{\phi}; \mathbf{y}, \mathbf{z}) \, \mathrm{h}\left(\mathbf{z} | \mathbf{y}, \boldsymbol{\phi} = \boldsymbol{\phi}^{[t]}\right) \mathrm{d}\mathbf{z} \tag{4.14a}$$

With a general specification of the complete data, this function can be written

$$\mathrm{Q}(\boldsymbol{\phi}; \boldsymbol{\phi}^{[t]}) = \int \mathrm{L}(\boldsymbol{\phi}; \mathbf{x}) \, \mathrm{k}\left(\mathbf{x} | \mathbf{y}, \boldsymbol{\phi} = \boldsymbol{\phi}^{[t]}\right) \mathrm{d}\mathbf{x}, \tag{4.14b}$$

$$\mathrm{Q}(\boldsymbol{\phi}; \boldsymbol{\phi}^{[t]}) = \int \mathrm{L}(\boldsymbol{\phi}; \mathbf{x}) \, \mathrm{k}\left(\mathbf{x} | \mathbf{y}, \boldsymbol{\phi} = \boldsymbol{\phi}^{[t]}\right) \mathrm{d}\mathbf{x}, \tag{4.14b}$$

with

$$\mathrm{k}(\mathbf{x} | \mathbf{y}, \boldsymbol{\phi}) = \mathrm{f}\left(\mathbf{x} | \boldsymbol{\phi}\right) / \mathrm{g}\left(\mathbf{y} | \boldsymbol{\phi}\right) \tag{4.15}$$

**2) Phase M called “Maximization”**

We update the current value of the parameter by maximizing the function obtained at phase E with respect to $\boldsymbol{\phi}$, i.e.

$$\boldsymbol{\phi}^{[t+1]} = \arg\max_{\Phi} \mathrm{Q}(\boldsymbol{\phi}; \boldsymbol{\phi}^{[t]}) \tag{4.16}$$

There is a generalized version of the algorithm called GEM in which the discounted value does not necessarily maximize $\mathrm{Q}$ but simply increases it, i.e., satisfies it $\mathrm{Q}(\boldsymbol{\phi}^{[t+1]};\boldsymbol{\phi}^{[t]}) \geq \mathrm{Q}(\boldsymbol{\phi}^{[t]};\boldsymbol{\phi}^{[t]})$.

## 14. Special cases

### 141. Regular exponential family

We consider here the case where the distribution of the complete data belongs to the regular exponential family which can be written in the following general form:

$$\mathrm{f}\left(\mathbf{x}\,|\,\boldsymbol{\phi}\right) = \mathrm{b}(\mathbf{x})\exp\left[\boldsymbol{\phi}'\mathbf{t}(\mathbf{x})\right]/a\left(\boldsymbol{\phi}\right) \tag{4.17}$$

Here $\boldsymbol{\phi}$ is the vector $(k \, \mathrm{x} \, 1)$ of so-called canonical parameters, $\mathbf{t}(\mathbf{x})$ the vector $(k \, \mathrm{x} \, 1)$ of the corresponding exhaustive statistics, and $\mathrm{a}(\boldsymbol{\phi})$ of $\mathrm{b}(\mathbf{x})$ the scalar functions.

The exhaustive statistic $\mathbf{t}(\mathbf{x})$ of the canonical parameter $\boldsymbol{\phi}$ is characterized by:

$$\mathrm{E}\left[\mathbf{t}(\mathbf{x})\,|\,\boldsymbol{\phi}\right] = \partial \ln\left[\mathrm{a}\left(\boldsymbol{\phi}\right)\right]/\partial\boldsymbol{\phi} \tag{4.18a}$$

$$\mathrm{Var}\left[\mathbf{t}(\mathbf{x})\,|\,\boldsymbol{\phi}\right] = \partial^2 \ln\left[\mathrm{a}\left(\boldsymbol{\phi}\right)\right]/\partial\boldsymbol{\phi}\partial\boldsymbol{\phi}' \tag{4.18b}$$

Considering the shape of the density in (4.17), phase E leads to the following Q function:

$$\mathrm{Q}(\boldsymbol{\phi};\boldsymbol{\phi}^{[t]}) = \boldsymbol{\phi}'\mathrm{E}_C^{[t]}\left[\mathbf{t}(\mathbf{x})\right] - \ln\left[\mathrm{a}\left(\boldsymbol{\phi}\right)\right] + cste \tag{4.19}$$

By setting the derivative of Q to zero, we obtain the following equation at phase M:

$$\mathrm{E}\left[\mathbf{t}(\mathbf{x})\right] = \mathrm{E}_C^{[t]}\left[\mathbf{t}(\mathbf{x})\right]$$

which can also be written in the style of Dempster, Laird and Rubin as

$$\boxed{\mathrm{E}\left[\mathbf{t}(\mathbf{x})\,|\,\boldsymbol{\phi}^{[t+1]}\right] = \mathrm{E}\left[\mathbf{t}(\mathbf{x})\,|\,\mathbf{y},\boldsymbol{\phi}=\boldsymbol{\phi}^{[t]}\right]} \tag{4.20}$$

and appears as a strange yet mythical equation of the EM algorithm.

If this equation has a solution in the parameter space $\Phi$, it is unique due to the convexity property of less than twice the log likelihood of the regular exponential family.

The preceding example of estimating the allele frequency at the human ABO blood group locus provides a very good illustration of this property. An exhaustive statistic of the allele frequencies of $p$ and $q$ consists, for a $N = y_+$ fixed total number of alleles, of the respective numbers of alleles, i.e. $t_A = 2x_{AA} + x_{AB} + x_{AO}$, and $t_B = 2x_{BB} + x_{AB} + x_{BO}$. In phase M, equation (4.18) is solved.

$$\mathrm{E}\left(t_A\,|\,p^{[t+1]},q^{[t+1]}\right) = \mathrm{E}\left(t_A\,|\,\mathbf{y},p^{[t]},q^{[t]}\right)$$

either

$$2Np^{[t+1]} = 2\mathrm{E}\left(x_{AA} \mid \mathbf{y}, p^{[t]}, q^{[t]}\right) + y_{AB} + \mathrm{E}\left(x_{AO} \mid \mathbf{y}, p^{[t]}, q^{[t]}\right) \tag{4.21}$$

with

$$\mathrm{E}\left(x_{AA} \mid y, p^{[t]}, q^{[t]}\right) = \frac{p^{[t]}}{p^{[t]} + 2r^{[t]}} y_A \tag{4.22}$$

since, conditional on $y_A$, $x_{AA}$ has a binomial distribution of parameters $y_A$ and $p/\left(p+2r\right)$. We can do the same for $q^{[t+1]}$ thus recovering expressions (4.5) and (4.6) established empirically at the beginning.

Another illustration consists in the ML and REML estimation of variance components in the Gaussian linear mixed model, as we will see in the second part of this chapter.

### 142. A posteriori mode

The EM algorithm can be very easily adapted to obtain the mode of the posterior distribution $\mathrm{p}\left(\boldsymbol{\phi} \mid \mathbf{y}\right)$. For the posterior low-density, there is an equivalent to formula (4.7) for the log likelihood, i.e.,

$$\boxed{\frac{\partial \ln \mathrm{p}\left(\boldsymbol{\phi} \mid \mathbf{y}\right)}{\partial \boldsymbol{\phi}} = \mathrm{E}_C\left[\frac{\partial \ln \mathrm{p}\left(\boldsymbol{\phi} \mid \mathbf{y}, \mathbf{z}\right)}{\partial \boldsymbol{\phi}}\right]} \tag{4.23}$$

Or $\mathrm{E}_C\left(.\right)$ indicates, as before, a conditional expectation taken with respect to $\mathbf{z} \mid \mathbf{y}, \boldsymbol{\phi}$.

From there, we can immediately deduce the two phases of the EM algorithm corresponding to the calculation of the a posteriori mode of $\boldsymbol{\phi}$.

Given the current value of the parameter $\boldsymbol{\phi}^{[t]}$ at iteration [t], phase E consists in specifying the function

$$\mathrm{Q}^*(\boldsymbol{\phi}; \boldsymbol{\phi}^{[t]}) = \mathrm{E}_C^{[t]}\left[\ln \mathrm{p}\left(\boldsymbol{\phi} \mid \mathbf{y}, \mathbf{z}\right)\right] \tag{4.24}$$

which, due to Bayes' theorem: $\mathrm{p}\left(\boldsymbol{\phi} \mid \mathbf{y}, \mathbf{z}\right) \propto \mathrm{p}\left(\mathbf{y}, \mathbf{z} \mid \boldsymbol{\phi}\right) \mathrm{p}\left(\boldsymbol{\phi}\right)$, reduces to

$$\mathrm{Q}^*(\boldsymbol{\phi}; \boldsymbol{\phi}^{[t]}) = \mathrm{Q}(\boldsymbol{\phi}; \boldsymbol{\phi}^{[t]}) + \ln \mathrm{p}\left(\boldsymbol{\phi}\right) + Cst \tag{4.25}$$

Here $\mathrm{Q}(\boldsymbol{\phi}; \boldsymbol{\phi}^{[t]}) = \mathrm{E}_C^{[t]}\left[\mathrm{L}(\boldsymbol{\phi}; \mathbf{x})\right]$ as before: i.e. (4.13) and (4.14ab).

In Phase M, we update the current value of $\boldsymbol{\phi}$ by searching for $\boldsymbol{\phi}^{[t+1]}$ the function that maximizes $\mathrm{Q}^*(\boldsymbol{\phi}; \boldsymbol{\phi}^{[t]})$ with respect to $\boldsymbol{\phi}$, i.e. $\boldsymbol{\phi}^{[t+1]} = \arg\max_{\Phi} \mathrm{Q}^*(\boldsymbol{\phi}; \boldsymbol{\phi}^{[t]})$.

## 15. Some properties

### 151. Monotonic increase in likelihood

Let: $\boldsymbol{\phi}^{[0]}, \boldsymbol{\phi}^{[1]}, \boldsymbol{\phi}^{[2]}, ..., \boldsymbol{\phi}^{[t]}, \boldsymbol{\phi}^{[t+1]}, ...$ be a sequence of iterations, we can establish the following theorem:

$$\boxed{\forall t, \mathrm{L}(\boldsymbol{\phi}^{[t+1]}; \mathbf{y}) \geq \mathrm{L}(\boldsymbol{\phi}^{[t]}; \mathbf{y})}, \tag{4.26}$$

equality only comes into play if and only if, from a certain rank, $\mathrm{Q}(\boldsymbol{\phi}^{[t+1]}; \boldsymbol{\phi}^{[t]}) = \mathrm{Q}(\boldsymbol{\phi}^{[t]}; \boldsymbol{\phi}^{[t]})$ and $\mathrm{h}(\mathbf{z} | \mathbf{y}, \boldsymbol{\phi}^{[t+1]}) = \mathrm{h}(\mathbf{z} | \mathbf{y}, \boldsymbol{\phi}^{[t]})$ or $\mathrm{k}(\mathbf{x} | \mathbf{y}, \boldsymbol{\phi}^{[t+1]}) = \mathrm{k}(\mathbf{x} | \mathbf{y}, \boldsymbol{\phi}^{[t]})$ .

This is a fundamental property of the algorithm which guarantees to the user that the algorithm progresses in the correct direction of increasing log-likelihood values.

The proof is interesting for shedding light on the understanding of the mechanisms underlying EM. It unfolds as follows.

According to the joint density definition, we have: $\mathrm{f}(\mathbf{y}, \mathbf{z} | \boldsymbol{\phi}) = \mathrm{g}(\mathbf{y} | \boldsymbol{\phi}) \mathrm{h}(\mathbf{z} | \mathbf{y}, \boldsymbol{\phi})$, and by taking logarithms $\ln \mathrm{g}(\mathbf{y} | \boldsymbol{\phi}) = \ln \mathrm{f}(\mathbf{y}, \mathbf{z} | \boldsymbol{\phi}) - \ln \mathrm{h}(\mathbf{z} | \mathbf{y}, \boldsymbol{\phi})$. If we integrate both sides with respect to the density of $\mathbf{z} | \mathbf{y}, \boldsymbol{\phi} = \boldsymbol{\phi}^{[t]}$, we get:

$$\mathrm{L}(\boldsymbol{\phi}; \mathbf{y}) = \mathrm{Q}(\boldsymbol{\phi}; \boldsymbol{\phi}^{[t]}) - \mathrm{H}(\boldsymbol{\phi}; \boldsymbol{\phi}^{[t]}), \tag{4.27}$$

Now

$$\mathrm{H}(\boldsymbol{\phi}; \boldsymbol{\phi}^{[t]}) = \int \ln \left[ \mathrm{h}(\mathbf{z} | \mathbf{y}, \boldsymbol{\phi}) \right] \mathrm{h}\left( \mathbf{z} | \mathbf{y}, \boldsymbol{\phi} = \boldsymbol{\phi}^{[t]} \right) \mathrm{d}\mathbf{z} \tag{4.28}$$

Let us express the change in log likelihood when moving from one EM iteration to the next $\mathrm{L}(\boldsymbol{\phi}^{[t+1]}; \mathbf{y}) - \mathrm{L}(\boldsymbol{\phi}^{[t]}; \mathbf{y})$, i.e. given (4.27), this change can be written as:

$$\begin{aligned} \mathrm{L}(\boldsymbol{\phi}^{[t+1]}; \mathbf{y}) - \mathrm{L}(\boldsymbol{\phi}^{[t]}; \mathbf{y}) = & \left[ \mathrm{Q}(\boldsymbol{\phi}^{[t+1]}; \boldsymbol{\phi}^{[t]}) - \mathrm{Q}(\boldsymbol{\phi}^{[t]}; \boldsymbol{\phi}^{[t]}) \right] \\ & - \left[ \mathrm{H}(\boldsymbol{\phi}^{[t+1]}; \boldsymbol{\phi}^{[t]}) - \mathrm{H}(\boldsymbol{\phi}^{[t]}; \boldsymbol{\phi}^{[t]}) \right] \end{aligned} \tag{4.29}$$

The phase M of the algorithm guarantees $\mathrm{Q}(\boldsymbol{\phi}^{[t+1]}; \boldsymbol{\phi}^{[t]}) - \mathrm{Q}(\boldsymbol{\phi}^{[t]}; \boldsymbol{\phi}^{[t]}) \geq 0$ whether it is a classical or generalized EM. As for the second term, consider the function $\mathrm{H}(\boldsymbol{\phi}; \boldsymbol{\phi}^{[t]}) - \mathrm{H}(\boldsymbol{\phi}^{[t]}; \boldsymbol{\phi}^{[t]})$; it can be written, in view of the definition in (4.28):

$$\mathrm{H}(\boldsymbol{\phi}; \boldsymbol{\phi}^{[t]}) - \mathrm{H}(\boldsymbol{\phi}^{[t]}; \boldsymbol{\phi}^{[t]}) = \int \ln \left[ \frac{\mathrm{h}\left( \mathbf{z} | \mathbf{y}, \boldsymbol{\phi} \right)}{\mathrm{h}\left( \mathbf{z} | \mathbf{y}, \boldsymbol{\phi} = \boldsymbol{\phi}^{[t]} \right)} \right] \mathrm{h}\left( \mathbf{z} | \mathbf{y}, \boldsymbol{\phi} = \boldsymbol{\phi}^{[t]} \right) \mathrm{d}\mathbf{z} \tag{4.30}$$

Since the logarithm is a concave function, we can bound this quantity by applying Jensen's inequality.

$$\int \ln\left[\frac{\mathrm{h}(\mathbf{z}\,|\,\mathbf{y},\boldsymbol{\phi})}{\mathrm{h}\left(\mathbf{z}|\,\mathbf{y},\boldsymbol{\phi}=\boldsymbol{\phi}^{[t]}\right)}\right]\mathrm{h}\left(\mathbf{z}|\,\mathbf{y},\boldsymbol{\phi}=\boldsymbol{\phi}^{[t]}\right)\mathrm{d}\,\mathbf{z} \leq \ln\int\frac{\mathrm{h}(\mathbf{z}\,|\,\mathbf{y},\boldsymbol{\phi})}{\mathrm{h}\left(\mathbf{z}|\,\mathbf{y},\boldsymbol{\phi}=\boldsymbol{\phi}^{[t]}\right)}\mathrm{h}\left(\mathbf{z}|\,\mathbf{y},\boldsymbol{\phi}=\boldsymbol{\phi}^{[t]}\right)\mathrm{d}\,\mathbf{z} = 0\,.$$

Equality only occurs if $\mathrm{h}(\mathbf{z}\,|\,\mathbf{y},\boldsymbol{\phi}) = \mathrm{h}\left(\mathbf{z}|\,\mathbf{y},\boldsymbol{\phi}=\boldsymbol{\phi}^{[t]}\right), \forall\boldsymbol{\phi}$ (cf. Rao, 1973, page 59, formula 1e6.6) hence

$$\mathrm{H}(\boldsymbol{\phi};\boldsymbol{\phi}^{[t]}) - \mathrm{H}(\boldsymbol{\phi}^{[t]};\boldsymbol{\phi}^{[t]}) \leq 0, \forall\boldsymbol{\phi} \tag{4.31}$$

which establishes the starting theorem (4.26).

Note that we could have performed the same demonstration starting from the relation $\ln\left[\mathrm{g}(\mathbf{y}\,|\,\boldsymbol{\phi})\right] = \ln\left[\mathrm{f}(\mathbf{x}\,|\,\boldsymbol{\phi})\right] - \ln\left[\mathrm{k}(\mathbf{x}\,|\,\mathbf{y},\boldsymbol{\phi})\right]$ (cf (4.15)), H then being defined by

$$\mathrm{H}(\boldsymbol{\phi};\boldsymbol{\phi}^{[t]}) = \int \ln\left[\mathrm{k}(\mathbf{x}\,|\,\mathbf{y},\boldsymbol{\phi})\right]\mathrm{k}\left(\mathbf{x}\,|\,\mathbf{y},\boldsymbol{\phi}=\boldsymbol{\phi}^{[t]}\right)\mathrm{d}\,\mathbf{z} \tag{4.32}$$

### 152. Internal Consistency

If $\boldsymbol{\phi}^{*}$ is a stationary point of $\mathrm{L}(\boldsymbol{\phi};\mathbf{y})$, it also makes the derivative of $\mathrm{Q}(\boldsymbol{\phi};\boldsymbol{\phi}^{*})$ with respect to $\boldsymbol{\phi}$ vanish, and conversely:

$$\left.\frac{\partial\,\mathrm{L}(\boldsymbol{\phi};\mathbf{y})}{\partial\boldsymbol{\phi}}\right|_{\boldsymbol{\phi}=\boldsymbol{\phi}^{*}} = \mathbf{0} \Leftrightarrow \left.\frac{\partial\,\mathrm{Q}(\boldsymbol{\phi};\boldsymbol{\phi}^{*})}{\partial\boldsymbol{\phi}}\right|_{\boldsymbol{\phi}=\boldsymbol{\phi}^{*}} = \mathbf{0} \tag{4.33}$$

This theorem follows from a corollary of (4.7) and (4.9). Indeed, by definition, $\mathrm{Q}(\boldsymbol{\phi};\boldsymbol{\phi}_0) = \mathrm{E}_C^0\left[\mathrm{L}(\boldsymbol{\phi};\mathbf{x})\right]$ where $\mathrm{E}_C^0(.)$ denotes a conditional expectation taken with respect to the distribution of $\mathbf{z}|\,\mathbf{y},\boldsymbol{\phi}=\boldsymbol{\phi}_0$, and $\frac{\partial\,\mathrm{Q}(\boldsymbol{\phi};\boldsymbol{\phi}_0)}{\partial\boldsymbol{\phi}} = \frac{\partial}{\partial\boldsymbol{\phi}}\left\{\mathrm{E}_C^0\left[\mathrm{L}(\boldsymbol{\phi};\mathbf{x})\right]\right\}$. Due to equality (4.9), we can interchange the differentiation and expectation operators so that $\frac{\partial\,\mathrm{Q}(\boldsymbol{\phi};\boldsymbol{\phi}_0)}{\partial\boldsymbol{\phi}} = \mathrm{E}_C^0\left[\frac{\partial\,\mathrm{L}(\boldsymbol{\phi};\mathbf{x})}{\partial\boldsymbol{\phi}}\right]$ and evaluate these two functions of $\boldsymbol{\phi}$ at the point $\boldsymbol{\phi}_0$, then considering (4.7):

$$\left.\frac{\partial\,\mathrm{Q}(\boldsymbol{\phi};\boldsymbol{\phi}_0)}{\partial\boldsymbol{\phi}}\right|_{\boldsymbol{\phi}=\boldsymbol{\phi}_0} = \left.\frac{\partial\,\mathrm{L}(\boldsymbol{\phi};\mathbf{y})}{\partial\boldsymbol{\phi}}\right|_{\boldsymbol{\phi}=\boldsymbol{\phi}_0} \tag{4.34}$$

Theorem (4.31) follows from this by applying (4.34) to $\boldsymbol{\phi}_0 = \boldsymbol{\phi}^{*}$ a stationary point of $\mathrm{L}(\boldsymbol{\phi};\mathbf{y})$. This property of internal consistency, known as "self - consistency" in the English-speaking world, is attributed to Fisher (1922) and has been the subject of numerous rediscoveries since the 1930s. Note that, due to (4.27), property (4.33) implies

$$\left.\frac{\partial \mathrm{H}(\boldsymbol{\phi};\boldsymbol{\phi}_{\mathbf{0}})}{\partial \boldsymbol{\phi}}\right|_{\boldsymbol{\phi}=\boldsymbol{\phi}_{\mathbf{0}}} = \mathbf{0} \tag{4.35}$$

McLachlan and Krishnan (1997, page 85) first establish (4.35) from (4.31) and deduce (4.34) and (4.33). In any case, this result is fundamental for establishing the convergence properties of EM iterations to a stationary point of $\mathrm{L}(\boldsymbol{\phi};\mathbf{y})$.

### 153. Convergence towards a stationary point

The question of algorithm convergence is addressed by several theorems corresponding to the different conditions and variants of these conditions. We will not delve into all these developments, important though they may be, but difficult for the non-specialist to grasp. The reader is referred to the work of McLachlan and Krishan (1997) and, for more details, to the article by Wu (1983). We will limit ourselves to the following two results:

We denote $£(L_0) = \{\boldsymbol{\phi} \in \Phi; \mathrm{L}(\boldsymbol{\phi};\mathbf{y}) = L_0\}$ the subset of $\Phi$ whose log likelihoods $\mathrm{L}(\boldsymbol{\phi};\mathbf{y})$ have the same given value $L_0$.

<u>Theorem:</u> Let there be a sequence of EM or GEM iterations: $\boldsymbol{\phi}^{[0]}, \boldsymbol{\phi}^{[1]}, \boldsymbol{\phi}^{[2]}, ..., \boldsymbol{\phi}^{[t]}, \boldsymbol{\phi}^{[t+1]}, ...$, which satisfies the condition $\left.\frac{\partial \mathrm{Q}(\boldsymbol{\phi};\boldsymbol{\phi}^{[t]})}{\partial \boldsymbol{\phi}}\right|_{\boldsymbol{\phi}=\boldsymbol{\phi}^{[t+1]}} = \mathbf{0}$. When the function $\frac{\partial \mathrm{Q}(\boldsymbol{\phi};\boldsymbol{\Psi})}{\partial \boldsymbol{\phi}}$ is continuous at $\boldsymbol{\phi}$ and $\boldsymbol{\Psi}$, $\boldsymbol{\phi}^{[t]} \rightarrow \boldsymbol{\phi}*$ when $t \rightarrow +\infty$ where $\boldsymbol{\phi}*$ is a stationary point (it satisfies $\mathrm{L}'(\boldsymbol{\phi}*;\mathbf{y}) = \mathbf{0}$) which is such that $\mathrm{L}(\boldsymbol{\phi}*;\mathbf{y}) = L* = \mathrm{Lim}\, \mathrm{L}\left(\boldsymbol{\phi}^{[t]};\mathbf{y}\right)$ if either of the following conditions is satisfied:

a) card $£(L*)$ is a singleton

b) card $£(L*)$ is not a singleton but is finite and $\left\|\boldsymbol{\phi}^{[t+1]} - \boldsymbol{\phi}^{[t]}\right\| \rightarrow 0$, when $t \rightarrow +\infty$.

The proof in case b) relies on the following reasoning. Given the regularity conditions, $\mathrm{L}(\boldsymbol{\phi}^{[t]};\mathbf{y})$ converges to a value $L*$ corresponding to the point $\boldsymbol{\phi}*$ in $£(L*)$ satisfying

$$\left.\frac{\partial \mathbf{L}(\boldsymbol{\phi};\mathbf{y})}{\partial \boldsymbol{\phi}}\right|_{\boldsymbol{\phi}=\boldsymbol{\phi}^*} = \left.\frac{\partial \mathrm{Q}(\boldsymbol{\phi};\boldsymbol{\phi}^*)}{\partial \boldsymbol{\phi}}\right|_{\boldsymbol{\phi}=\boldsymbol{\phi}^*} = \mathrm{Lim}_{t \rightarrow \infty} \left[\left.\frac{\partial \mathrm{Q}(\boldsymbol{\phi};\boldsymbol{\phi}^{[t]})}{\partial \boldsymbol{\phi}}\right|_{\boldsymbol{\phi}=\boldsymbol{\phi}^{[t+1]}}\right] = \mathbf{0}.$$

This theorem therefore does not guarantee convergence to a global maximum of the log-likelihood $\mathrm{L}(\boldsymbol{\phi};\mathbf{y})$. If $\mathrm{L}\left(\boldsymbol{\phi};\mathbf{y}\right)$ there are several stationary points, the convergence of a sequence of EM iterations to one of them (local or global maximum, or saddle point) will depend on the starting value. When the stationary point is a saddle point, a very small perturbation of this value will divert the sequence of EM iterations away from the saddle point.

It should be noted that the convergence of $\mathrm{L}(\boldsymbol{\phi};\mathbf{y})$ to $L*$ does not automatically imply convergence of $\boldsymbol{\phi}^{[t]}$ to $\boldsymbol{\phi}*$; certain conditions are necessary for this, such as the continuity condition of the function $\left[\partial \mathrm{Q}(\boldsymbol{\phi};\boldsymbol{\Psi})\right]/\partial\boldsymbol{\phi}$. Thus, Boyles (1983) relates an example of the convergence of a GEM not to a single point but to the points of a circle.

<u>Corollary:</u> this relates to the case where the function $\mathrm{L}(\boldsymbol{\phi};\mathbf{y})$ is unimodal with a single stationary point $\boldsymbol{\phi}*$ inside $\Phi$. We are therefore in the case a) of a singleton and, if the function $\dfrac{\partial \mathrm{Q}(\boldsymbol{\phi};\boldsymbol{\Psi})}{\partial\boldsymbol{\phi}}$ is continuous at $\boldsymbol{\phi}$ and at $\boldsymbol{\Psi}$, any sequence of EM iterations, whatever the starting value, converges to the unique global maximum of $\mathrm{L}(\boldsymbol{\phi};\mathbf{y})$.

### 154. Information Partitioning

We have shown that $\mathrm{f}\left(\mathbf{x}|\boldsymbol{\phi}\right)=\mathrm{g}\left(\mathbf{y}|\boldsymbol{\phi}\right)\mathrm{k}\left(\mathbf{x}|\mathbf{y},\boldsymbol{\phi}\right)$ (cf. 4.15). Taking the logarithm and differentiating twice with respect to $\boldsymbol{\phi}$, we obtain:

$$-\frac{\partial^2 \ln \mathrm{g}\left(\mathbf{y}|\boldsymbol{\phi}\right)}{\partial\boldsymbol{\phi}\partial\boldsymbol{\phi}'}=-\frac{\partial^2 \ln \mathrm{f}\left(\mathbf{x}|\boldsymbol{\phi}\right)}{\partial\boldsymbol{\phi}\partial\boldsymbol{\phi}'}+\frac{\partial^2 \ln \mathrm{k}(\mathbf{x}|\mathbf{y},\boldsymbol{\phi})}{\partial\boldsymbol{\phi}\partial\boldsymbol{\phi}'}$$

The second member involves the missing data. To evaluate its actual contribution, we will take its expected value with respect to the conditional distribution of $\mathbf{z}$ given $\mathbf{y}$ and $\boldsymbol{\phi}$, denoted as before $\mathrm{E}_C\left(.\right)$, hence

$$-\frac{\partial^2 \mathrm{L}\left(\boldsymbol{\phi};\mathbf{y}\right)}{\partial\boldsymbol{\phi}\partial\boldsymbol{\phi}'}=-\mathrm{E}_C\left[\frac{\partial^2 \mathrm{L}\left(\boldsymbol{\phi};\mathbf{x}\right)}{\partial\boldsymbol{\phi}\partial\boldsymbol{\phi}'}\right]+\mathrm{E}_C\left[\frac{\partial^2 \ln \mathrm{k}(\mathbf{x}|\mathbf{y},\boldsymbol{\phi})}{\partial\boldsymbol{\phi}\partial\boldsymbol{\phi}'}\right] \tag{4.36}$$

This formula can be written symbolically in the form

$$\boxed{\mathrm{I}\left(\boldsymbol{\phi};\mathbf{y}\right)=\mathcal{I}_c\left(\boldsymbol{\phi};\mathbf{x}\right)-\mathcal{I}_m\left(\boldsymbol{\phi};\mathbf{y}\right)} \tag{4.37}$$

which can be interpreted as a partitioning of information into its components.

The first term corresponds to the information matrix (minus twice the Hessian of the log likelihood) relative to $\boldsymbol{\phi}$ that is provided by the observed data $\mathbf{y}$.

$$\mathrm{I}(\boldsymbol{\phi};\mathbf{y}) = -\frac{\partial^2 \mathrm{L}(\boldsymbol{\phi};\mathbf{y})}{\partial\boldsymbol{\phi}\partial\boldsymbol{\phi}'}. \tag{4.38}$$

The second term represents the information matrix of the complete data $\mathbf{x}$ averaged with respect to the conditional distribution of the missing data $\mathbf{z}$ given the observed data $\mathbf{y}$ and the parameter $\boldsymbol{\phi}$, i.e.

$$\mathcal{I}_c(\boldsymbol{\phi};\mathbf{x}) = -\mathrm{E}_C\left[\frac{\partial^2 \mathrm{L}(\boldsymbol{\phi};\mathbf{x})}{\partial\boldsymbol{\phi}\partial\boldsymbol{\phi}'}\right]. \tag{4.39}$$

The term noted

$$\mathcal{I}_m(\boldsymbol{\phi};\mathbf{y}) = -\mathrm{E}_C\left[\frac{\partial^2 \ln \mathrm{k}(\mathbf{x}\,|\,\mathbf{y},\boldsymbol{\phi})}{\partial\boldsymbol{\phi}\partial\boldsymbol{\phi}'}\right] \tag{4.40}$$

can be interpreted, in view of (4.37), with the loss of information $\mathcal{I}_c(\boldsymbol{\phi};\mathbf{x}) - \mathrm{I}(\boldsymbol{\phi};\mathbf{y})$ resulting from the act of observing $\mathbf{y}$ and not, $\mathbf{x}$ hence its name of missing information.

As initially shown by Louis (1982), this term can be evaluated quite easily. Let $\mathbf{S}(\boldsymbol{\phi};\mathbf{y}) = \dfrac{\partial \mathrm{L}(\boldsymbol{\phi};\mathbf{y})}{\partial\boldsymbol{\phi}}$ and be $\mathbf{S}(\boldsymbol{\phi};\mathbf{x}) = \dfrac{\partial \mathrm{L}(\boldsymbol{\phi};\mathbf{x})}{\partial\boldsymbol{\phi}}$ the functions of the score relating respectively to the observed data and the complete data, it can be shown (see Appendix IV-B) that

$$\mathcal{I}_m(\boldsymbol{\phi};\mathbf{y}) = \mathrm{Var}_C\left[\mathbf{S}(\boldsymbol{\phi};\mathbf{x})\right] \tag{4.41}$$

That is to say that the missing information is the variance of the score of the complete data, variance taken with respect to the conditional distribution of $\mathbf{z}$ knowing $\mathbf{y}$ and $\boldsymbol{\phi}$.

This result follows directly from the following lemma (see appendix IV-A)

$$\frac{\partial^2 \mathrm{L}(\boldsymbol{\phi};\mathbf{y})}{\partial\boldsymbol{\phi}\partial\boldsymbol{\phi}'} = \mathrm{E}_C\left[\frac{\partial^2 \mathrm{L}(\boldsymbol{\phi};\mathbf{x})}{\partial\boldsymbol{\phi}\partial\boldsymbol{\phi}'}\right] + \mathrm{Var}_C\left[\frac{\partial \mathrm{L}(\boldsymbol{\phi};\mathbf{x})}{\partial\boldsymbol{\phi}}\right]$$

which can also be written $-\mathrm{I}(\boldsymbol{\phi};\mathbf{y}) = -\mathcal{I}_c(\boldsymbol{\phi};\mathbf{x}) + \mathrm{Var}_C\left[\mathbf{S}(\boldsymbol{\phi};\mathbf{x})\right]$ QED.

As $\mathrm{E}_C\left[\mathbf{S}(\boldsymbol{\phi};\mathbf{x})\right] = \mathbf{S}(\boldsymbol{\phi};\mathbf{y})$ (cf. 4.7), the expression simplifies to

$$\mathcal{I}_m(\boldsymbol{\phi};\mathbf{y}) = \mathrm{E}_C\left[\mathbf{S}(\boldsymbol{\phi};\mathbf{x})\mathbf{S}'(\boldsymbol{\phi};\mathbf{x})\right] - \mathbf{S}(\boldsymbol{\phi};\mathbf{y})\mathbf{S}'(\boldsymbol{\phi};\mathbf{y}) \tag{4.42a}$$

and, locally at the ML estimation point $\boldsymbol{\phi} = \hat{\boldsymbol{\phi}}$ such that $\mathbf{S}(\hat{\boldsymbol{\phi}};\mathbf{y}) = \mathbf{0}$, we have

$$\mathcal{I}_m\left(\hat{\boldsymbol{\phi}};\mathbf{y}\right) = \mathrm{E}_C\left[\mathbf{S}(\boldsymbol{\phi};\mathbf{x})\mathbf{S}'(\boldsymbol{\phi};\mathbf{x})\right]\Big|_{\boldsymbol{\phi}=\hat{\boldsymbol{\phi}}} \tag{4.42b}$$

hence a means of calculating the observed information

$$\mathrm{I}\left(\hat{\boldsymbol{\phi}};\mathbf{y}\right) = \mathcal{I}_c\left(\hat{\boldsymbol{\phi}};\mathbf{x}\right) - \mathcal{I}_m\left(\hat{\boldsymbol{\phi}};\mathbf{y}\right) \tag{4.43}$$

### 155. Convergence rate

The EM algorithm implicitly assumes the existence of a map M from the parametric space $\Phi$ onto itself, since, by construction, the transition from $\boldsymbol{\phi}^{[k]}$ to $\boldsymbol{\phi}^{[k+1]}$ is unique. We can therefore write:

$$\boldsymbol{\phi}^{[k+1]} = \mathbf{M}\left(\boldsymbol{\phi}^{[k]}\right) \tag{4.44}$$

Here $\mathbf{M}(\boldsymbol{\phi})_{(r \mathrm{x} 1)} = \left[M_1(\boldsymbol{\phi}), M_2(\boldsymbol{\phi}), ..., M_i(\boldsymbol{\phi}), ..., M_r(\boldsymbol{\phi})\right]'$ and $\boldsymbol{\phi}_{(r \mathrm{x} 1)} = \{\phi_i\}$.

By performing a first-order Taylor expansion of $\mathbf{M}\left(\boldsymbol{\phi}^{[k]}\right)$ about $\boldsymbol{\phi} = \boldsymbol{\phi}^{[k-1]}$, we obtain:

$$\boldsymbol{\phi}^{[k+1]} - \boldsymbol{\phi}^{[k]} \approx \mathbf{J}\left(\boldsymbol{\phi}^{[k-1]}\right)\left(\boldsymbol{\phi}^{[k]} - \boldsymbol{\phi}^{[k-1]}\right) \tag{4.45}$$

In this formula, $\mathbf{J}(\boldsymbol{\phi})$ is the Jacobian matrix $(r \,\mathrm{x}\, r)$ whose element $(i, j)$ is written

$$\mathbf{J}_{ij}(\boldsymbol{\phi}) = \partial M_i / \partial \phi_j$$

Or $M_i$ is the i-th element of $\mathbf{M}$ and $\phi_j$ the j-th element of the vector $\boldsymbol{\phi}$. If $\boldsymbol{\phi}^{[k-1]} \to \boldsymbol{\phi}^*$ then, under the usual continuity conditions, $\mathbf{J}\left(\boldsymbol{\phi}^{[k-1]}\right) \to \mathbf{J}\left(\boldsymbol{\phi}^*\right)$ so that from a certain rank onwards, we can write $\boldsymbol{\phi}^{[k+1]} - \boldsymbol{\phi}^{[k]} \approx \mathbf{J}\left(\boldsymbol{\phi}^*\right)\left(\boldsymbol{\phi}^{[k]} - \boldsymbol{\phi}^{[k-1]}\right)$.

The speed of convergence

$$v = \lim\nolimits_{k \to \infty} \left\|\boldsymbol{\phi}^{[k+1]} - \boldsymbol{\phi}^{[k]}\right\| / \left\|\boldsymbol{\phi}^{[k]} - \boldsymbol{\phi}^{[k-1]}\right\| \tag{4.46}$$

is then governed by the largest eigenvalue of $\mathbf{J}\left(\boldsymbol{\phi}^*\right)$, $v = \max_{1 \le i \le r} \lambda_i$, a high value of this eigenvalue implying slow convergence.

In the case of the exponential family, DLR showed that

$$\mathbf{J}\left(\boldsymbol{\phi}^*\right) = \left\{\mathrm{var}\left[\mathbf{t}(\mathbf{x}) \,|\, \boldsymbol{\phi}^*\right]\right\}^{-1} \mathrm{var}\left[\mathbf{t}(\mathbf{x}) \,|\, \boldsymbol{\phi}^*, \mathbf{y}\right] \tag{4.47}$$

Or $\mathbf{t}(\mathbf{x})$ is the vector for exhaustive statistics $\boldsymbol{\phi}$ based on complete data $\mathbf{x}$.

In general, these same authors have established that

$$\mathbf{J}\left(\boldsymbol{\phi}^*\right) = \mathcal{I}_c^{-1}\left(\boldsymbol{\phi}^*;\mathbf{x}\right) \mathcal{I}_m\left(\boldsymbol{\phi}^*;\mathbf{y}\right) \tag{4.48}$$

which measures the fraction of complete information that is lost due to the non-observation of $\mathbf{z}$ incomplete data $\mathbf{y}$. If the information loss due to the existence of incomplete data is small, convergence will be rapid; this information loss can also vary depending on the components of the model $\boldsymbol{\phi}$. The role of the model generating the complete data is therefore crucial to convergence performance.

As such $\mathcal{I}_m(\boldsymbol{\phi};\mathbf{y}) = \mathcal{I}_c(\boldsymbol{\phi};\mathbf{x}) - \mathrm{I}(\boldsymbol{\phi};\mathbf{y})$, formula (4.48) can also be written

$$\mathbf{J}(\boldsymbol{\phi}^*) = \mathbf{I}_r - \mathcal{I}_c^{-1}(\boldsymbol{\phi}^*;\mathbf{x})\,\mathrm{I}(\boldsymbol{\phi}^*;\mathbf{y}) \tag{4.49}$$

To be consistent with the numerical literature, it is the matrix $\mathbf{I}_r - \mathbf{J}(\boldsymbol{\phi}^*) = \mathcal{I}_c^{-1}(\boldsymbol{\phi}^*;\mathbf{x})\,\mathrm{I}(\boldsymbol{\phi}^*;\mathbf{y})$ whose smallest eigenvalue defines the performance of the algorithm which, sometimes, is referred to as the convergence rate matrix.

Expression (4.49) also leads to expressing the information matrix of the observed data in the form

$$\mathrm{I}(\boldsymbol{\phi}^*;\mathbf{y}) = \mathcal{I}_c(\boldsymbol{\phi}^*;\mathbf{x})\left[\mathbf{I}_r - \mathbf{J}(\boldsymbol{\phi}^*)\right] \tag{4.50}$$

and conversely:

$$\begin{aligned}
\mathrm{I}^{-1}(\boldsymbol{\phi}^*;\mathbf{y}) &= \left[\mathbf{I}_r - \mathbf{J}(\boldsymbol{\phi}^*)\right]^{-1} \mathcal{I}_c^{-1}(\boldsymbol{\phi}^*;\mathbf{x}) \\
&= \left\{\mathbf{I}_r + \left[\mathbf{I}_r - \mathbf{J}(\boldsymbol{\phi}^*)\right]^{-1} \mathbf{J}(\boldsymbol{\phi}^*)\right\} \mathcal{I}_c^{-1}(\boldsymbol{\phi}^*;\mathbf{x}) \\
&= \mathcal{I}_c^{-1}(\boldsymbol{\phi}^*;\mathbf{x}) + \left[\mathbf{I}_r - \mathbf{J}(\boldsymbol{\phi}^*)\right]^{-1} \mathbf{J}(\boldsymbol{\phi}^*)\, \mathcal{I}_c^{-1}(\boldsymbol{\phi}^*;\mathbf{x})
\end{aligned} \tag{4.51}$$

This formula is the basis of an algorithm called "Supplemented" EM» (Meng and Rubin,1991) allowing the calculation of the asymptotic accuracy of ML estimates obtained via the EM algorithm.

About $\boldsymbol{\phi} = \boldsymbol{\phi}^*$, we can write, a first- order Taylor expansion of $\boldsymbol{\phi}^{[k+1]} = \mathbf{M}(\boldsymbol{\phi}^{[k]})$:

$$\boldsymbol{\phi}^{[k+1]} - \boldsymbol{\phi}^* \approx \mathbf{J}(\boldsymbol{\phi}^*)\left(\boldsymbol{\phi}^{[k]} - \boldsymbol{\phi}^*\right) \tag{4.52}$$

A formula that indicates the linear nature of the convergence of EM iterations. An algorithm with this type of convergence can be accelerated, notably by the multivariate version of Aitken's acceleration method. We have

$$\boldsymbol{\phi}^* - \boldsymbol{\phi}^{[k-1]} = \left(\boldsymbol{\phi}^{[k]} - \boldsymbol{\phi}^{[k-1]}\right) + \left(\boldsymbol{\phi}^{[k+1]} - \boldsymbol{\phi}^{[k]}\right) + \left(\boldsymbol{\phi}^{[k+2]} - \boldsymbol{\phi}^{[k+1]}\right) + ... + \left(\boldsymbol{\phi}^{[k+h-1]} - \boldsymbol{\phi}^{[k+h]}\right) + ..$$

However, due to the expression (4.45),

$$\boldsymbol{\phi}^{[k+h+1]} - \boldsymbol{\phi}^{[k+h]} = \mathbf{J}^h\left(\boldsymbol{\phi}^*\right)\left(\boldsymbol{\phi}^{[k]} - \boldsymbol{\phi}^{[k-1]}\right)$$

and, substituting into the previous expression, we get:

$$\boldsymbol{\phi}^* = \boldsymbol{\phi}^{[k-1]} + \left[\sum\nolimits_{h=0}^{\infty} \mathbf{J}^h\left(\boldsymbol{\phi}^*\right)\right]\left(\boldsymbol{\phi}^{[k]} - \boldsymbol{\phi}^{[k-1]}\right)$$

or, alternatively, by using the property of convergence of the geometric series $\sum\nolimits_{h=0}^{\infty} \mathbf{J}^h\left(\boldsymbol{\phi}^*\right)$ to $\left[\mathbf{I}_r - \mathbf{J}\left(\boldsymbol{\phi}^*\right)\right]^{-1}$ when its eigenvalues are between 0 and 1

$$\boldsymbol{\phi}^* = \boldsymbol{\phi}^{[k-1]} + \left[\mathbf{I}_r - \mathbf{J}\left(\boldsymbol{\phi}^*\right)\right]^{-1}\left(\boldsymbol{\phi}^{[k]} - \boldsymbol{\phi}^{[k-1]}\right) \tag{4.53}$$

Laird, Lange, and Stram (1987) proposed a numerical approximation of $\mathbf{J}\left(\boldsymbol{\phi}^*\right)$ the variance component from the EM iteration history, which they applied to the calculation of REML estimates for linear mixed models of repeated data analysis. Thus, from iteration $k$, we can project, if all goes well, to the neighborhood of $\boldsymbol{\phi}^*$, thereby reducing the calculations and saving considerable time.

## 16. Variants

From the basic theory formulated by DLR, several variations have developed to address the need to adapt it to the difficulties that might be encountered, either in the implementation of phases E and M, or in obtaining additional results or improved performance. Without claiming to be exhaustive, we will list the main ones.

### 161. “Gradient-EM”

This technique is used when there is no analytical solution to phase M. In the version described by Lange (1995), it is performed using the Newton-Raphson method. Given the current values of the parameters $\boldsymbol{\phi}^{[t]}$, a series of internal iterations is initiated $\boldsymbol{\phi}^{[t;k]}$ using the gradient and Hessian expressions of the function $\mathrm{Q}(\boldsymbol{\phi};\boldsymbol{\phi}^{[t]})$ with the dot notation:

$$-\ddot{\mathrm{Q}}(\boldsymbol{\phi};\boldsymbol{\phi}^{[t]})\Big|_{\boldsymbol{\phi}=\boldsymbol{\phi}^{[t;k]}}\left(\boldsymbol{\phi}^{[t;k+1]} - \boldsymbol{\phi}^{[t;k]}\right) = \dot{\mathrm{Q}}(\boldsymbol{\phi};\boldsymbol{\phi}^{[t]})\Big|_{\boldsymbol{\phi}=\boldsymbol{\phi}^{[t;k]}} \tag{4.54}$$

It can be numerically advantageous not to proceed to convergence by reducing the number of internal iterations to just one, $\boldsymbol{\phi}^{[t;1]} = \boldsymbol{\phi}^{[t+1;0]}$ as Lange envisions. In this case, however, it is important to ensure that the function $\mathrm{Q}(\boldsymbol{\phi};\boldsymbol{\phi}^{[t]})$ is augmented and that the process remains within the framework of a generalized EM.

In some situations, the expression of $\mathrm{E}\left[\ddot{\mathrm{Q}}(\boldsymbol{\phi};\boldsymbol{\phi}^{[t]})\right]$ with respect to the distribution of $\mathbf{y}$ is much simpler than that of $\ddot{\mathrm{Q}}(\boldsymbol{\phi};\boldsymbol{\phi}^{[t]})$ and we will then resort to a Fisher algorithm (Titterington, 1984; Foulley, Jaffrézic and Robert-Granié, 2000).

### 162. ECM and ECME

The Expectation Conditional Maximization (ECM) technique was introduced by Meng and Rubin (1993) to simplify the maximization phase when it involves different types of parameters. The parameter vector $\boldsymbol{\phi} = \left(\boldsymbol{\gamma}', \boldsymbol{\theta}'\right)'$ is partitioned into sub vectors (e.g. $\boldsymbol{\gamma}$, and $\boldsymbol{\theta}$), and the function is then maximized $\mathrm{Q}(\boldsymbol{\phi};\boldsymbol{\phi}^{[t]})$ successively with respect to $\boldsymbol{\gamma}$, $\boldsymbol{\theta}$ being fixed, and then with respect to $\boldsymbol{\theta}$, $\boldsymbol{\gamma}$ fixed, i.e.:

$$\boldsymbol{\gamma}^{[t+1]} = \arg\max \mathrm{Q}(\boldsymbol{\gamma}, \boldsymbol{\theta}^{[t]}; \boldsymbol{\phi}^{[t]}), \tag{4.55a}$$

$$\boldsymbol{\theta}^{[t+1]} = \arg\max \mathrm{Q}(\boldsymbol{\gamma}^{[t+1]}, \boldsymbol{\theta}; \boldsymbol{\phi}^{[t]}). \tag{4.55b}$$

In the so-called ECME ("Expectation Conditional Maximization Either") version due to Liu and Rubin (1994), one of the previous conditional maximization steps is carried out by direct maximization of the likelihood $\mathrm{L}(\boldsymbol{\phi};\mathbf{y})$ of the observed data, for example:

$$\boldsymbol{\theta}^{[t+1]} = \arg\max \mathrm{L}(\boldsymbol{\gamma}^{[t+1]}, \boldsymbol{\theta}; \mathbf{y}). \tag{4.56}$$

### 163. Stochastic EM

This method was introduced by Celeux and Diebolt (1985) for the linear machine estimation of the parameters of a mixture distribution. The principle of this method, abbreviated as SEM (Stochastic EM), lies in maximizing the log-likelihood of $\mathrm{L}\left(\boldsymbol{\phi};\mathbf{x}\right) = \mathrm{lnf}\left(\mathbf{x} \mid \boldsymbol{\phi}\right)$ the complete data based not on its analytical expectation, but on a numerical evaluation $\mathrm{lnf}\left(\mathbf{y}, \mathbf{z}^{[t]} \mid \boldsymbol{\phi}\right)$ performed by simulating a sample $\mathbf{z}^{[t]}$ of missing data drawn from the conditional distribution of the data with density $\mathrm{h}\left(\mathbf{z}^{[t]} \mid \mathbf{y}, \boldsymbol{\phi} = \boldsymbol{\phi}^{[t]}\right)$. Besides its simplicity, this method had the advantage of avoiding the algorithm's blocking at stable but undesirable stationary points (Celeux, Chauveau, and Diebolt, 1995).

Wei and Tanner (1990) revisited this idea to calculate the $\mathrm{Q}\left(\boldsymbol{\phi};\boldsymbol{\phi}^{[t]}\right)$ phase E function when it is no longer analytically feasible using a classical Monte Carlo approximation of an expectation (Robert and Casella, 1999; formula 5.3.4, page 208). Specifically, the procedure is as follows:

a) drawing $m$ samples $\mathbf{z}_1, \mathbf{z}_2, ..., \mathbf{z}_j, ..., \mathbf{z}_m$ of $\mathbf{z}$ extracted from $\mathrm{h}\left(\mathbf{z} \mid \mathbf{y}, \boldsymbol{\phi} = \boldsymbol{\phi}^{[t]}\right)$,

b) approximating $\mathrm{Q}\left(\boldsymbol{\phi};\boldsymbol{\phi}^{[t]}\right)$ by

$$\tilde{\mathrm{Q}}\left(\boldsymbol{\phi};\boldsymbol{\phi}^{[t]}\right) = \frac{1}{m}\sum\nolimits_{j=1}^{m} \mathrm{lnf}\left(\mathbf{y}, \mathbf{z}_j \mid \boldsymbol{\phi}\right) \tag{4.57}$$

Obviously for $m = 1$, Monte Carlo EM (MCEM) reduces exactly to Stochastic EM (SEM), and for $m \to \infty$, MCEM is equivalent to EM. It is therefore advantageous to modulate the values of $m$ during the iterative process (Tanner, 1996; Hobert,); starting for example from $m_0 = 1$ and, increasing continuously and indefinitely $m$ according to an appropriate progression, we thus mimic a simulated annealing algorithm where the inverse of $m$ plays the role of the temperature (Celeux, Chauveau and Diebolt, 1995).

There are variations in these basic algorithms (Nielsen, 2000). For example, there is the so-called "SAEM" (Stochastic Approximate EM) algorithm. In the version by Celeux and Diebolt (1992), the current parameter $\boldsymbol{\phi}^{[t]}$ is updated using SAEM by combining the updated values $\boldsymbol{\phi}_{SEM}^{[t+1]}$ of SEM and $\boldsymbol{\phi}_{EM}^{[t+1]}$ EM according to the following formula:

$$\boldsymbol{\phi}^{[t+1]} = \gamma_{t+1}\boldsymbol{\phi}_{SEM}^{[t+1]} + \left(1 - \gamma_{t+1}\right)\boldsymbol{\phi}_{EM}^{[t+1]} \tag{4.58}$$

where the $\gamma_t$ form a sequence of real numbers decreasing from $\gamma_0 = 1$ to $\gamma_\infty = 0$ with the following two conditions: $\mathrm{Lim}\left(\gamma_t / \gamma_{t+1}\right) = 1$ and $\sum\nolimits_t \gamma_t \to \infty$ when $t \to \infty$. These two conditions ensure the almost sure convergence of the SAEM iteration sequence towards a local maximum of likelihood.

In doing so, at each step we achieve a balance between a pure EM update and a purely stochastic update, the latter component being dominant at the start but diminishing over the iterations in favor of the EM component.

In the version by Delyon, Lavielle and Moulines (1999), this combination occurs in phase E based on the previous function Q noted here $\underline{\mathrm{Q}}\left(\boldsymbol{\phi};\boldsymbol{\phi}^{[t]}\right)$ and the simulated part in (4.57) according to the formula

$$\underline{Q}\left(\boldsymbol{\phi};\boldsymbol{\phi}^{[t+1]}\right) = \gamma_{t+1}\left[\frac{1}{m_{t+1}}\sum\nolimits_{j=1}^{m_{t+1}} \ln f\left(\mathbf{y},\mathbf{z}_{j,t+1} \mid \boldsymbol{\phi}\right)\right] + \left(1-\gamma_{t+1}\right)\underline{Q}\left(\boldsymbol{\phi};\boldsymbol{\phi}^{[t]}\right). \tag{4.59}$$

Similarly, the initially dominant purely simulated component will diminish over the iterations. The advantage over MCEM lies in its consideration of all simulated values from the outset, whereas only those $m_t$ simulated at step t are considered in the MCEM algorithm. The convergence conditions of this algorithm were discussed by Delyon, Lavielle, and Moulines (1999) and by Kuhn and Lavielle (2002) when the missing data simulation process is performed using MCMC. More details and different kinds of application can be found in Lavielle’s book (2015) chapter III,9.

### 164. EM supplemented

This algorithm, called "Supplemented EM" (SEM for short), was introduced by Meng and Rubin (1991) to complement classical EM, to obtain the accuracy of ML estimates in $\boldsymbol{\phi}$ the form of the asymptotic variance-covariance matrix of $\hat{\boldsymbol{\phi}}$.

The starting point of this algorithm is the formula giving the expression for the inverse of the Fisher information matrix relating to the $\boldsymbol{\phi}$ view previously discussed (see 4.51), namely:

$$\mathrm{I}^{-1}\left(\hat{\boldsymbol{\phi}};\mathbf{y}\right) = \mathcal{I}_c^{-1}\left(\hat{\boldsymbol{\phi}};\mathbf{x}\right) + \left[\mathbf{I}_r - \mathbf{J}\left(\hat{\boldsymbol{\phi}}\right)\right]^{-1}\mathbf{J}\left(\hat{\boldsymbol{\phi}}\right)\mathcal{I}_c^{-1}\left(\hat{\boldsymbol{\phi}};\mathbf{x}\right)$$

based on the inverse $\mathcal{I}_c^{-1}\left(\hat{\boldsymbol{\phi}};\mathbf{x}\right)$ of the information matrix of the complete data $\mathbf{x}$ averaged with respect to the conditional distribution of the missing data and of the Jacobian matrix $\mathbf{J}(\boldsymbol{\phi})$ whose element $ij$ is defined by $r_{ij} = \partial M_i / \partial \phi_j$.

In the exponential family, there is no difficulty in obtaining $\mathcal{I}_c^{-1}\left(\hat{\boldsymbol{\phi}};\mathbf{x}\right)$. The crucial contribution of Meng and Rubin (1991) was to have shown how the matrix could be numerically evaluated $\mathbf{J}\left(\hat{\boldsymbol{\phi}}\right)$ from the implementation of classical EM.

Let us assume, following McLachlan and Krishnan (1997): $\boldsymbol{\phi}_{(j)}^{[t]} = \left(\hat{\phi}_1, \hat{\phi}_2, ..., \hat{\phi}_{j-1}, \phi_j^{[t]}, ..., \hat{\phi}_r\right)'$, $r_{ij}$ can be written as follows:

$$r_{ij} = \mathrm{Lim}_{t\to\infty} \frac{\mathrm{M}_i\left(\boldsymbol{\phi}_{(j)}^{[t]}\right) - \hat{\phi}_i}{\phi_j^{[t]} - \hat{\phi}_j} \tag{4.60}$$

In fact, the EM algorithm performs the application $\mathrm{M}$ during the transition from one iteration to the next. In practice, starting from $\boldsymbol{\phi}_{(j)}^{[t]}$ the current value, the next EM iteration with respect to the component $\phi_i^{[t+1]}$ thus yields the value of, $\mathrm{M}_i\left(\boldsymbol{\phi}_{(j)}^{[t]}\right)$ from which the value of is deduced $r_{ij}$ using formula (4.58). This calculation is performed for different values of $t$ to ultimately retaining only the stable values of $r_{ij}$. McLachlan and Krishnan (1997) note that the characteristics of the matrix $\mathbf{I}_r - \mathbf{J}\left(\hat{\boldsymbol{\phi}}\right)$ thus obtained are good diagnostic tools for the solution $\hat{\boldsymbol{\phi}}$ obtained. Thus, if this matrix is not positive definite, this indicates that EM converges to a saddle point undetectable by the classical procedure. It will then be necessary to restart an EM sequence from these values, affected by an appropriate perturbation.

Another way to obtain the accuracy of the estimate $\hat{\boldsymbol{\phi}}$ is to start from the general formula $\mathrm{I}\left(\hat{\boldsymbol{\phi}};\mathbf{y}\right) = \mathcal{I}_c\left(\hat{\boldsymbol{\phi}};\mathbf{y}\right) - \mathcal{I}_m\left(\hat{\boldsymbol{\phi}};\mathbf{y}\right)$ and use Louis's formula seen in (4.42b), in which $\mathcal{I}_m\left(\hat{\boldsymbol{\phi}};\mathbf{y}\right) = \mathrm{E}_C\left[\mathbf{S}(\boldsymbol{\phi};\mathbf{x})\mathbf{S}'(\boldsymbol{\phi};\mathbf{x})\right]\Big|_{\boldsymbol{\phi}=\hat{\boldsymbol{\phi}}}$ can be evaluated by simulation by taking the $m$ sample mean of the product of the score $\mathbf{S}\left(\boldsymbol{\phi};\mathbf{y},\mathbf{z}_j\right)$ and its transpose (Tanner, 1996). Classical or parametric bootstrapping techniques can also be used.

### 165. PX-EM

The EM algorithm is a standard for calculating maximum likelihood estimates. Its success stems from its simplicity of formulation, its numerical stability, and the diversity of its applications. However, its convergence rate can be slow in certain types of problems, leading to attempts to address this issue. In the case of mixed models, several authors have proposed procedures for "normalizing" random effects (Foulley and Quaas, 1995; Lindström and Bates, 1988; Meng and van Dyk, 1998; Wolfinger and Tobias, 1998). This principle was adopted and then generalized by Liu, Rubin, and Wu (1998) in a new version of the algorithm called "Parameter Expanded EM" (PX-EM for short).

This theory is based on the concept of parametric expansion to a space larger $\boldsymbol{\varphi}$ than the original space by adding a working parameter vector $\boldsymbol{\alpha}$ such that $\boldsymbol{\varphi} = \left(\boldsymbol{\phi}_*^{'}, \boldsymbol{\alpha}'\right)'$ where $\boldsymbol{\phi}_*$ plays the same role in the complete data density $\mathrm{p}_X\left[\mathbf{x}|\boldsymbol{\varphi} = \left(\boldsymbol{\phi}_*, \boldsymbol{\alpha}_0\right)\right]$ of the extended model X as $\boldsymbol{\phi}$ in that $\mathrm{p}(\mathbf{x}|\boldsymbol{\phi})$ of the original model O. This expansion must satisfy the following two conditions:

1) unambiguous return to the original space using the function $\boldsymbol{\phi} = \mathrm{R}(\boldsymbol{\varphi})$

2) preservation of the complete data model for $\boldsymbol{\alpha}$ taken at its reference value $\boldsymbol{\alpha}_0$ in the sense that $\mathrm{p}_X\left[\mathbf{x}|\boldsymbol{\varphi}=(\boldsymbol{\phi}_*, \boldsymbol{\alpha}_0)\right] = \mathrm{p}_X(\mathbf{x}|\boldsymbol{\phi} = \boldsymbol{\phi}_*)$.

The first condition means that the log likelihood remains unchanged $\mathrm{L}(\boldsymbol{\gamma};\mathbf{y})=\mathrm{L}(\boldsymbol{\gamma}_*,\boldsymbol{\alpha};\mathbf{y})$ regardless of the $\boldsymbol{\alpha}$ chosen value. The second condition is exploited by setting $\boldsymbol{\alpha}$ the value to its reference value $\boldsymbol{\alpha}_0$ in phase E—as in an ECM algorithm—which greatly simplifies the implementation of this step, making it identical to that of a classic EMO algorithm.

The example from Liu, Rubin, and Wu (1998) illustrates these principles. It is a very simple linear random model generated by the following two-level hierarchical approach:

1) $y \mid z \sim \mathcal{N}(z,1)$ where $y$ denotes the observed variable and $z$ the missing variable;

2) $z \mid \theta, \sigma^2 \sim \mathcal{N}(\theta, \sigma^2)$ where the expected value $\theta$ of the distribution $z$ is the unknown parameter and the variance $\sigma^2$ is assumed to be known.

Note that this is equivalent to writing: 1) $y = z + e;\ e \sim \mathcal{N}(0,1)$, and 2) $z = \theta + u;\ u \sim \mathcal{N}(0, \sigma^2)$ or, marginally $y = \theta + u + e$ and we recognize here a random linear model structure. In the classical EMO algorithm, we proceed as follows.

Phase E: $z$ given an exhaustive statistic of $\theta$, we replace $z$ with its conditional expectation $\tilde{z}^{[t]} = \mathrm{E}\left(z \mid \theta^{[t]}, \sigma^2, y\right)$. Due to the assumption of normality of distributions, this expectation can be written as the regression equation of $y$ at $z$,

$\tilde{z}^{[t]} = \mathrm{E}\left(z \mid \theta^{[t]}, \sigma^2\right) + \mathrm{Cov}(y, z)(\mathrm{var}\ y)^{-1}\left[y - \mathrm{E}\left(\mathrm{y} \mid \theta^{[t]}, \sigma^2\right)\right]$, considering 1) and 2),

$$\tilde{z}^{[t]} = \theta^{[t]} + \frac{\sigma^2}{1+\sigma^2}\left(y - \theta^{[t]}\right) = \frac{\theta^{[t]} + \sigma^2 y}{1+\sigma^2} \tag{4.61}$$

Phase M: We solve the equation $\mathrm{E}\left(z \mid \theta^{[t+1]}, \sigma^2\right) = \mathrm{E}\left(z \mid y, \theta^{[t]}, \sigma^2\right)$ which has the solution $\theta^{[t+1]} = \dfrac{\theta^{[t]} + \sigma^2 y}{1+\sigma^2}$, hence the expression for the difference between this iteration EM0 and the true estimator ($y$):

$$\theta_{EMO}^{[t+1]} - \theta_{ML} = \frac{\theta^{[t]} - y}{1+\sigma^2} \tag{4.62}$$

formula which indicates that convergence will be slower the $\sigma^2$ closer it gets to zero.

Liu, Rubin, and Wu (1998) formulate the reparametrized model (called X) by including a decentering $\alpha$ : 1) $y \mid z \sim \mathcal{N}(z + \alpha, 1)$ and 2) $z \mid \theta_*, \sigma^2 \sim \mathcal{N}(\theta_*, \sigma^2)$. To detail the reasoning, we can explicitly state the log-likelihood of the complete data:

$$-2\,\mathrm{L}\left(y, z; \theta_*, \alpha, \sigma^2\right) = \left[\left(z - \theta_*\right)^2 / \sigma^2\right] + \left(y - z - \alpha\right)^2 \tag{4.63}$$

We then recover the property that $z$ is an exhaustive statistic of $\theta_*$. Phase E remains unchanged since the distribution of $z \mid \theta_*, \alpha = 0, \sigma^2, y$ is identical to the distribution of $z \mid \theta, \sigma^2, y$. In phase M, we solve $\mathrm{E}\left(z \mid \theta_*^{[t+1]}, \sigma^2\right) = \tilde{z}^{[t]}$ i.e. $\theta_*^{[t+1]} = \dfrac{\theta^{[t]} + \sigma^2 y}{1 + \sigma^2}$. As for $\alpha$, we have, given the expression (4.61), $\alpha^{[t+1]} = y - \dfrac{\theta^{[t]} + \sigma^2 y}{1 + \sigma^2}$ and $\theta^{[t+1]} = \alpha^{[\mathrm{t}+1]} + \theta_*^{[t+1]}$ that is to say, $\theta^{[t+1]} = y$ so that convergence is obtained already at the $1^{st}$ iteration. We can express the relationship between the two algorithms in the form of the following equation:

$$\theta_{PX}^{[t+1]} = \theta_{EMO}^{[t+1]} + \left(\alpha^{[\mathrm{t}+1]} - \alpha_0\right),$$

Liu, Rubin, and Wu (1998) highlight this to show that phase M of the PX algorithm can exploit the information provided by the difference through regression $\left(\alpha^{[\mathrm{t}+1]} - \alpha_0\right)$ to adjust the equation $\theta_{EMO}^{[t+1]}$. Liu and Wu (1999) revisited this same example in a slightly different form: 1) $y \mid \theta, \alpha, w \sim \mathcal{N}(\theta - \alpha + w, 1)$ and 2) $w \mid \theta, \alpha, \sigma^2 \sim \mathcal{N}(\alpha, \sigma^2)$ in which the decentering focuses on the $w$ initially centered missing random variable.

Extensions of PX have also been proposed by Liu, Rubin and Wu (1999) and van Dyk and Meng (2001) for Bayesian inference on the posterior law $\boldsymbol{\phi} \mid \mathbf{y}$ within the framework of the so-called "Data augmentation" algorithm of Tanner and Wong (1987).

# 2. Application to the linear mixed model

## 21. Model with one random factor

### 211. EM-REML

For simplicity, we will place ourselves within the framework of the linear model with a single random factor, $\mathbf{y} = \mathbf{X}\boldsymbol{\beta} + \mathbf{Z}\mathbf{u} + \mathbf{e}$ with $\mathrm{E}(\mathbf{y}) = \mathbf{X}\boldsymbol{\beta}$, $\mathbf{u} \sim \mathcal{N}(\mathbf{0}, \sigma_1^2 \mathbf{I}_q)$, $\mathbf{e} \sim \mathcal{N}(\mathbf{0}, \sigma_0^2 \mathbf{I}_N)$ and $\mathrm{Cov}(\mathbf{u}, \mathbf{e}') = \mathbf{0}$, or in short $\mathbf{y} \sim \mathcal{N}(\mathbf{X}\boldsymbol{\beta}, \mathbf{Z}\mathbf{Z}'\sigma_1^2 + \mathbf{I}_N \sigma_0^2)$.

The observable data (or incomplete data in EM terminology) consists of the vector $\mathbf{y}$. The vector of missing data $\mathbf{z} = (\boldsymbol{\beta}', \mathbf{u}')'$ is chosen as the concatenation of $\boldsymbol{\beta}$ and $\mathbf{u}$. Here, following Dempster, Laird, and Rubin (1977), $\boldsymbol{\beta}$ is not considered a parameter, but a spurious random variable whose variance tends towards an infinite limiting value. Therefore, it will be eliminated by integration, hence the obtaining of REML: cf. the Bayesian interpretation of REML (Harville, 1974).

Under these conditions, $\boldsymbol{\phi} = \left(\sigma_u^2, \sigma_e^2\right)'$ and $\mathbf{x} = (\mathbf{y}', \boldsymbol{\beta}', \mathbf{u}')'$ so that the density of $\mathbf{x}$ factorizes into $\mathrm{p}(\mathbf{x} \mid \boldsymbol{\phi}) \propto \mathrm{p}\left(\mathbf{y} \mid \boldsymbol{\beta}, \mathbf{u}, \sigma_0^2\right) \mathrm{p}\left(\mathbf{u} \mid \sigma_1^2\right)$ In the Gaussian case, we immediately obtain:

$$\ln \mathrm{p}\left(\mathbf{y} \mid \boldsymbol{\beta}, \mathbf{u}, \sigma_0^2\right) = \ln \mathrm{p}\left(\mathbf{e} \mid \sigma_0^2\right) = -½\left(N \ln 2\pi + \mathrm{N} \ln \sigma_0^2 + \mathbf{e}'\mathbf{e} / \sigma_0^2\right), \qquad \text{(4.64 a)}$$

$$\ln \mathrm{p}\left(\mathbf{u} \mid \sigma_1^2\right) = -½\left(q \ln 2\pi + q \ln \sigma_u^2 + \mathbf{u}'\mathbf{u} / \sigma_1^2\right) \qquad \text{(4.6 4b)}$$

and, denoting by $\mathrm{L}_0\left(\sigma_0^2; \mathbf{e}\right) = \ln \mathrm{p}\left(\mathbf{y} \mid \boldsymbol{\beta}, \mathbf{u}, \sigma_0^2\right)$, the log likelihood of $\sigma_0^2$ based on $\mathbf{e}$, and by $\mathrm{L}_1\left(\sigma_1^2; \mathbf{u}\right) = \ln \mathrm{p}\left(\mathbf{u} \mid \sigma_1^2\right)$, that of $\sigma_1^2$ based on $\mathbf{u}$, the log likelihood of $\boldsymbol{\phi}$ based on $\mathbf{x}$ is partitioned into two components which each involve only one of the two parameters:

$$\mathrm{L}(\boldsymbol{\phi}; \mathbf{x}) = \mathrm{L}_0\left(\sigma_0^2; \mathbf{e}\right) + \mathrm{L}_1\left(\sigma_1^2; \mathbf{u}\right) + cste. \qquad \text{(4.65)}$$

This separability property of the log likelihood can be used in phase E when explicitly defining the function $\mathrm{Q}\left(\boldsymbol{\phi}; \boldsymbol{\phi}^{[t]}\right) = \mathrm{E}_c^{[t]}\left[\mathrm{L}(\boldsymbol{\phi}; \mathbf{x})\right]$ which, regarding (4.65), decomposes similarly into:

$$\mathrm{Q}\left(\boldsymbol{\phi}; \boldsymbol{\phi}^{[t]}\right) = \mathrm{Q}_0\left(\sigma_0^2; \boldsymbol{\phi}^{[t]}\right) + \mathrm{Q}_1\left(\sigma_1^2; \boldsymbol{\phi}^{[t]}\right) \qquad \text{(4.66)}$$

Or

$$\mathrm{Q}_0\left(\sigma_0^2; \boldsymbol{\phi}^{[t]}\right) = \mathrm{E}_c^{[t]}\left[\mathrm{L}_0\left(\sigma_0^2; \mathbf{e}\right)\right] = -½\left[N \ln 2\pi + \mathrm{N} \ln \sigma_e^2 + \mathrm{E}_c^{[t]}(\mathbf{e}'\mathbf{e}) / \sigma_0^2\right], \qquad \text{(4.67a)}$$

$$\mathrm{Q}_1\left(\sigma_1^2;\boldsymbol{\phi}^{[t]}\right) = \mathrm{E}_c^{[t]}\left[\mathrm{L}_1\left(\sigma_1^2;\mathbf{u}\right)\right] = -½\left[q\ln 2\pi + q\ln\sigma_e^2 + \mathrm{E}_c^{[t]}\left(\mathbf{u}'\mathbf{u}\right)/\sigma_1^2\right], \quad \text{(4.67b)}$$

$\mathrm{E}_c^{[t]}(.)$ designating, as before, an expectation taken with respect to the conditional law of $\mathbf{z}\,|\,\mathbf{y},\boldsymbol{\phi}=\boldsymbol{\phi}^{[t]}$.

Phase M consists of maximizing f $\mathrm{Q}\left(\boldsymbol{\phi};\boldsymbol{\phi}^{[t]}\right)$ with respect to $\boldsymbol{\phi}$ f, i.e., f(x) = 0, given (4.64), maximizing f $\mathrm{Q}_0\left(\sigma_0^2;\boldsymbol{\phi}^{[t]}\right)$ with respect to f, $\sigma_0^2$ and maximizing f $\mathrm{Q}_1\left(\sigma_1^2;\boldsymbol{\phi}^{[t]}\right)$ with respect to f $\sigma_1^2$. The first derivatives of these functions are:

$$\frac{\partial\left(-2\mathrm{Q}_0\right)}{\partial\sigma_0^2} = \frac{N}{\sigma_0^2} - \frac{\mathrm{E}_c^{[t]}\left(\mathbf{e}'\mathbf{e}\right)}{\sigma_0^4}, \quad \text{(4.68a)}$$

$$\frac{\partial\left(-2\mathrm{Q}_1\right)}{\partial\sigma_1^2} = \frac{q}{\sigma_1^2} - \frac{\mathrm{E}_c^{[t]}\left(\mathbf{u}'\mathbf{u}\right)}{\sigma_1^4} \quad \text{(4.68b)}$$

Their cancellation immediately leads to:

$$\sigma_0^{2[t+1]} = \mathrm{E}_c^{[t]}\left(\mathbf{e}'\mathbf{e}\right)/N, \quad \text{(4.69a)}$$

$$\sigma_1^{2[t+1]} = \mathrm{E}_c^{[t]}\left(\mathbf{u}'\mathbf{u}\right)/q, \quad \text{(4.69b).}$$

This development was carried out thoroughly, step by step, for pedagogical reasons. In fact, these extremely simple results could have been obtained directly by referring to:

1) to another definition of complete data not including observed data but $\mathbf{x} = \left(\boldsymbol{\beta}',\mathbf{u}',\mathbf{e}'\right)'$;

2) to the exhaustive statistics $\mathbf{e}'\mathbf{e}$ of $\sigma_0^2$ and $\mathbf{u}'\mathbf{u}$ of $\sigma_1^2$, then by equating their prior expectations to their respective conditional expectations, i.e., $\mathrm{E}\left(\mathbf{e}'\mathbf{e}\,|\,\sigma_0^{2[t+1]}\right) = \mathrm{E}_c^{[t]}\left(\mathbf{e}'\mathbf{e}\right)$ and $\mathrm{E}\left(\mathbf{u}'\mathbf{u}\,|\,\sigma_1^{2[t+1]}\right) = \mathrm{E}_c^{[t]}\left(\mathbf{u}'\mathbf{u}\right)$.

Based on formulas (4.69ab), we note from the outset that EM iterations involving the expectation of positive-definite quadratic forms will therefore remain within the parametric space, and this is an important property of the EM algorithm. It now remains to define $\mathrm{E}_c^{[t]}\left(\mathbf{e}'\mathbf{e}\right)$ and $\mathrm{E}_c^{[t]}\left(\mathbf{u}'\mathbf{u}\right)$. Let us begin with the latter form, which is the simplest. By definition

$$\mathrm{E}_c^{[t]}\left(\mathbf{u}'\mathbf{u}\right) = \mathrm{E}\left(\mathbf{u}\,|\,\mathbf{y},\boldsymbol{\phi}=\boldsymbol{\phi}^{[t]}\right)'\mathrm{E}\left(\mathbf{u}\,|\,\mathbf{y},\boldsymbol{\phi}=\boldsymbol{\phi}^{[t]}\right) + \mathrm{tr}\left[\mathrm{var}\left(\mathbf{u}\,|\,\mathbf{y},\boldsymbol{\phi}=\boldsymbol{\phi}^{[t]}\right)\right] \quad \text{(4.70)}$$

Now,

$$\mathrm{E}\left(\mathbf{u}\,|\,\mathbf{y},\boldsymbol{\phi}=\boldsymbol{\phi}^{[t]}\right)=\hat{\mathbf{u}}^{[t]} \tag{4.71}$$

is the BLUP $\mathbf{u}$ based on $\boldsymbol{\phi}^{[t]}=\left(\sigma_0^{2[t]},\sigma_1^{2[t]}\right)'$ either the solution of the following system:

$$\begin{bmatrix}\mathbf{X}'\mathbf{X} & \mathbf{X}'\mathbf{Z}\\ \mathbf{Z}'\mathbf{X} & \mathbf{Z}'\mathbf{Z}+\lambda^{[t]}\mathbf{I}_q\end{bmatrix}\begin{bmatrix}\hat{\boldsymbol{\beta}}^{[t]}\\ \hat{\mathbf{u}}^{[t]}\end{bmatrix}=\begin{bmatrix}\mathbf{X}'\mathbf{y}\\ \mathbf{Z}'\mathbf{y}\end{bmatrix} \tag{4.72}$$

where $\lambda^{[t]}=\sigma_0^{2[t]}/\sigma_1^{2[t]}$.

And

$$\mathrm{var}\left(\mathbf{u}\,|\,\mathbf{y},\boldsymbol{\phi}=\boldsymbol{\phi}^{[t]}\right)=\mathrm{var}\left(\hat{\mathbf{u}}^{[t]}-\mathbf{u}\right)=\mathbf{C}_{uu}^{[t]}\sigma_0^{2[t]} \tag{4.73}$$

Notice $\mathbf{C}_{uu}^{[t]}$ is the block relating to random effects in the inverse of the coefficient matrix of Henderson's equations, i.e.

$$\mathbf{C}^{[t]}=\begin{bmatrix}\mathbf{C}_{\beta\beta}^{[t]} & \mathbf{C}_{\beta u}^{[t]}\\ \mathbf{C}_{u\beta}^{[t]} & \mathbf{C}_{uu}^{[t]}\end{bmatrix}=\begin{bmatrix}\mathbf{X}'\mathbf{X} & \mathbf{X}'\mathbf{Z}\\ \mathbf{Z}'\mathbf{X} & \mathbf{Z}'\mathbf{Z}+\lambda^{[t]}\mathbf{I}_q\end{bmatrix}^{-} \tag{4.74}$$

Substituting (4.71) and (4.73) into (4.70) and then (4.69b), we get:

$$\sigma_1^{2[t+1]}=\left[\hat{\mathbf{u}}^{[t]\prime}\hat{\mathbf{u}}^{[t]}+\mathrm{tr}\left(\mathbf{C}_{uu}^{[t]}\right)\sigma_0^{2[t]}\right]/q. \tag{4.75}$$

The same reasoning applies to the expression of $\mathrm{E}_c^{[t]}(\mathbf{e}'\mathbf{e})$, i.e.

$$\mathrm{E}_c^{[t]}(\mathbf{e}'\mathbf{e})=\mathrm{E}\left(\mathbf{e}\,|\,\mathbf{y},\boldsymbol{\phi}=\boldsymbol{\phi}^{[t]}\right)'\mathrm{E}\left(\mathbf{e}\,|\,\mathbf{y},\boldsymbol{\phi}=\boldsymbol{\phi}^{[t]}\right)+\mathrm{tr}\left[\mathrm{var}\left(\mathbf{e}\,|\,\mathbf{y},\boldsymbol{\phi}=\boldsymbol{\phi}^{[t]}\right)\right].$$

Let $\mathbf{T}=(\mathbf{X},\mathbf{Z})$ and $\boldsymbol{\theta}=(\boldsymbol{\beta}',\mathbf{u}')'$, the moments of the conditional distribution of $\mathbf{e}$ can be written:

$$\mathrm{E}\left(\mathbf{e}\,|\,\mathbf{y},\boldsymbol{\phi}=\boldsymbol{\phi}^{[t]}\right)=\mathbf{y}-\mathbf{T}\,\mathrm{E}\left(\boldsymbol{\theta}\,|\,\mathbf{y},\boldsymbol{\phi}=\boldsymbol{\phi}^{[t]}\right)=\mathbf{y}-\mathbf{T}\hat{\boldsymbol{\theta}}^{[t]}, \tag{4.76 a}$$

$$\mathrm{var}\left(\mathbf{e}\,|\,\mathbf{y},\boldsymbol{\phi}=\boldsymbol{\phi}^{[t]}\right)=\mathbf{T}\,\mathrm{var}\left(\boldsymbol{\theta}\,|\,\mathbf{y},\boldsymbol{\phi}=\boldsymbol{\phi}^{[t]}\right)\mathbf{T}'=\mathbf{T}\mathbf{C}^{[t]}\mathbf{T}'\sigma_0^{2[t]}. \tag{4.76 b}$$

$\hat{\boldsymbol{\theta}}^{[t]}=\left(\hat{\boldsymbol{\beta}}^{[t]}{}',\hat{\mathbf{u}}^{[t]}{}'\right)'$ is a solution to system (4.72) and $\mathbf{C}^{[t]}$ a generalized inverse (cf 4.74) of the coefficient matrix.

It can be shown by matrix manipulation (see Appendix IV-B) that:

$$\left(\mathbf{y}-\mathbf{T}\hat{\boldsymbol{\theta}}^{[t]}\right)'\left(\mathbf{y}-\mathbf{T}\hat{\boldsymbol{\theta}}^{[t]}\right)=\mathbf{y}'\mathbf{y}-\hat{\boldsymbol{\theta}}^{[t]\prime}\mathbf{T}'\mathbf{y}-\lambda^{[t]}\hat{\mathbf{u}}^{[t]\prime}\hat{\mathbf{u}}^{[t]}, \tag{4.77 a}$$

$$\mathrm{tr}\left(\mathbf{C}^{[t]}\mathbf{T}'\mathbf{T}\right)=\mathrm{rang}(\mathbf{X})+q-\lambda^{[t]}\,\mathrm{tr}\left(\mathbf{C}_{uu}^{[t]}\right) \tag{4.77 b}$$

from which we deduce the expression of $\sigma_0^{2[t+1]}$ :

$$\sigma_0^{2[t+1]} = \left\{ \mathbf{y}'\mathbf{y} - \hat{\boldsymbol{\theta}}^{[t]'}\mathbf{T}'\mathbf{y} - \lambda^{[t]}\hat{\mathbf{u}}^{[t]'}\hat{\mathbf{u}}^{[t]} + \left[ \text{rang}(\mathbf{X}) + q - \lambda^{[t]}\,\text{tr}\left(\mathbf{C}_{uu}^{[t]}\right) \right]\sigma_0^{2[t]} \right\} / N. \tag{4.78}$$

It is worth noting that this expression differs from that of the Henderson-type algorithm, while the formulas are identical for $\sigma_1^{2[t+1]}$ .

These expressions can be immediately generalized to the case of several uncorrelated random $\mathbf{u}_k \sim \mathcal{N}(\mathbf{0}, \sigma_k^2 \mathbf{I}_{q_k})$ , $\left(k = 1, 2, ..., K\right)$ such that $\mathbf{y} \sim \mathcal{N}(\mathbf{X}\boldsymbol{\beta}, \sum_{k=1}^{K} \mathbf{Z}_k \mathbf{Z}_k^{'} \sigma_k^2 + \mathbf{I}_N \sigma_0^2)$ . We then have:

$$\sigma_k^{2[t+1]} = \left[ \hat{\mathbf{u}}^{[t]'}\hat{\mathbf{u}}^{[t]} + \text{tr}\left(\mathbf{C}_{kk}^{[t]}\right)\sigma_0^{2[t]} \right] / q_k \tag{4.79}$$

and,

$$\begin{aligned} \sigma_0^{2[t+1]} = \{ & \mathbf{y}'\mathbf{y} - \hat{\boldsymbol{\theta}}^{[t]'}\mathbf{T}'\mathbf{y} - \sum_{k=1}^{K} \lambda_k^{[t]} \hat{\mathbf{u}}_k^{[t]'} \hat{\mathbf{u}}_k^{[t]} \\ & + \left[ \text{rang}(\mathbf{X}) + \sum_{k=1}^{K} q_k - \sum_{k=1}^{K} \lambda_k^{[t]}\,\text{tr}\left(\mathbf{C}_{kk}^{[t]}\right) \right]\sigma_0^{2[t]} \} / N \end{aligned}. \tag{4.80}$$

One of the difficulties in applying this algorithm lies in the need to calculate the term $\text{tr}\left(\mathbf{C}_{uu}^{[t]}\right)$ at each iteration $[t]$. In fact, we can write it $\mathbf{C}_{uu}$ in the form: $\mathbf{C}_{uu} = \left(\mathbf{Z}'\mathbf{S}\mathbf{Z} + \lambda\mathbf{I}_q\right)^{-1}$ where $\mathbf{S} = \mathbf{I}_N - \mathbf{X}\left(\mathbf{X}'\mathbf{X}\right)^{-}\mathbf{X}'$ is the classical projector onto the space orthogonal to that spanned by the columns of $\mathbf{X}$ . Let be the $\delta_i\left(\mathbf{B}\right)$ i-th eigenvalue of the matrix $\mathbf{B}$ , we know that: $\text{tr}\left(\mathbf{C}_{uu}\right) = \sum_i \delta_i^{-1}\left(\mathbf{Z}'\mathbf{S}\mathbf{Z} + \lambda\mathbf{I}_q\right)$ and that the i-th eigenvalue of $\mathbf{Z}'\mathbf{S}\mathbf{Z} + \lambda\mathbf{I}_q$ is obtained by a simple translation of the corresponding eigenvalue of $\mathbf{Z}'\mathbf{S}\mathbf{Z}$, $\delta_i\left(\mathbf{Z}'\mathbf{S}\mathbf{Z} + \lambda\mathbf{I}_q\right) = \delta_i\left(\mathbf{Z}'\mathbf{S}\mathbf{Z}\right) + \lambda$ hence $\text{tr}\left(\mathbf{C}_{uu}\right) = \sum_i \left[\delta_i\left(\mathbf{Z}'\mathbf{S}\mathbf{Z}\right) + \lambda\right]^{-1}$. The calculation of the eigenvalues of $\mathbf{Z}'\mathbf{S}\mathbf{Z}$ can therefore be carried out once and for all by using diagonalization or tridiagonalization (Smith and Graser, 1986).

### 212. EM-ML

If we want to obtain machine learning (ML) estimates of the variance components, we will need to consider it $\boldsymbol{\beta}$ as a parameter and no longer as a random variable. We thus define the parameter vector by $\boldsymbol{\phi} = \left(\sigma_u^2, \sigma_e^2, \boldsymbol{\beta}'\right)'$ and the $\mathbf{z}$ missing data vector by $\mathbf{z} = \mathbf{u}$. We decompose the density of the complete data $\mathbf{x} = \left(\mathbf{y}', \mathbf{z}'\right)'$ as before so that

$$\mathrm{L}(\boldsymbol{\phi};\mathbf{x}) = \mathrm{L}_0\left(\sigma_0^2,\boldsymbol{\beta};\mathbf{e}\right) + \mathrm{L}_1\left(\sigma_1^2;\mathbf{u}\right) + cste \qquad (4.81\ )$$

with

$$-2\mathrm{L}_0\left(\sigma_0^2,\boldsymbol{\beta};\mathbf{e}\right) = N\ln 2\pi + \mathrm{N}\ln\sigma_0^2 + (\mathbf{y}-\mathbf{X}\boldsymbol{\beta}-\mathbf{Z}\mathbf{u})'(\mathbf{y}-\mathbf{X}\boldsymbol{\beta}-\mathbf{Z}\mathbf{u})/\sigma_0^2$$

and

$$-2\mathrm{L}_1\left(\sigma_1^2;\mathbf{u}\right) = q\ln 2\pi + q\ln\sigma_u^2 + \mathbf{u}'\mathbf{u}/\sigma_1^2.$$

The expression $\mathrm{Q}_1\left(\sigma_1^2;\boldsymbol{\phi}^{[t]}\right)$ remains formally unchanged, so that, as before, $\sigma_1^{2[t+1]} = \mathrm{E}_c^{[t]}(\mathbf{u}'\mathbf{u})/q$.

Regarding $\mathrm{Q}_0\left(\sigma_0^2,\boldsymbol{\beta};\boldsymbol{\phi}^{[t]}\right)$, its expression is made explicit in the following form:

$$\begin{aligned}
-2\mathrm{Q}_0\left(\sigma_0^2,\boldsymbol{\beta};\boldsymbol{\phi}^{[t]}\right) = {} & N\ln 2\pi + \mathrm{N}\ln\sigma_0^2 + \\
& \left[\mathbf{y}-\mathbf{X}\boldsymbol{\beta}-\mathbf{Z}\,\mathrm{E}(\mathbf{u}\mid\mathbf{y},\boldsymbol{\phi}^{[t]})\right]'\left[\mathbf{y}-\mathbf{X}\boldsymbol{\beta}-\mathbf{Z}\,\mathrm{E}(\mathbf{u}\mid\mathbf{y},\boldsymbol{\phi}^{[t]})\right]/\sigma_0^2 \\
& + \mathrm{tr}\left[\mathbf{Z}\,\mathrm{var}\left(\mathbf{u}\mid\mathbf{y},\boldsymbol{\phi}^{[t]}\right)\mathbf{Z}'\right]/\sigma_0^2
\end{aligned} \qquad (4.82)$$

Differentiating with respect to $\boldsymbol{\beta}$, we obtain:

$$\partial(-2\mathrm{Q}_0)/\partial\boldsymbol{\beta} = -2\mathbf{X}'\left[\mathbf{y}-\mathbf{X}\boldsymbol{\beta}-\mathbf{Z}\,\mathrm{E}(\mathbf{u}\mid\mathbf{y},\boldsymbol{\phi}^{[t]})\right]/\sigma_0^2 \qquad (4.83)$$

By cancellation, the equation obtained does not depend on $\sigma_0^2$ and can be solved by $\boldsymbol{\beta}$:

$$\mathbf{X}'\mathbf{X}\boldsymbol{\beta}^{[t+1]} = \mathbf{X}'\mathbf{y} - \mathbf{X}'\mathbf{Z}\,\mathrm{E}(\mathbf{u}\mid\mathbf{y},\boldsymbol{\phi}^{[t]}) \qquad (4.84)$$

Furthermore, as $\mathbf{G}\mathbf{Z}'\mathbf{V}^{-1} = \left(\mathbf{Z}'\mathbf{R}^{-1}\mathbf{Z}+\mathbf{G}^{-1}\right)^{-1}\mathbf{Z}'\mathbf{R}^{-1}$, $\mathrm{E}(\mathbf{u}\mid\mathbf{y},\boldsymbol{\phi}^{[t]})$ is obtained from

$$\mathrm{E}(\mathbf{u}\mid\mathbf{y},\boldsymbol{\phi}^{[t]}) = \left(\mathbf{Z}'\mathbf{Z}+\lambda^{[k]}\mathbf{I}_q\right)^{-1}\mathbf{Z}'\left(\mathbf{y}-\mathbf{X}\boldsymbol{\beta}^{[t]}\right). \qquad (4.85)$$

To simplify the calculations, we can also solve these two equations simultaneously using the equations of the Henderson mixed model, i.e.

$$\begin{bmatrix} \mathbf{X}'\mathbf{X} & \mathbf{X}'\mathbf{Z} \\ \mathbf{Z}'\mathbf{X} & \mathbf{Z}'\mathbf{Z}+\lambda^{[t]}\mathbf{I}_q \end{bmatrix}\begin{bmatrix} \hat{\boldsymbol{\beta}}^{[t+1]} \\ \hat{\mathbf{u}}^{[t+1]} \end{bmatrix} = \begin{bmatrix} \mathbf{X}'\mathbf{y} \\ \mathbf{Z}'\mathbf{y} \end{bmatrix} \qquad (4.86)$$

Or $\hat{\mathbf{u}}^{[t+1]} = \mathrm{E}(\mathbf{u}\mid\mathbf{y},\sigma_0^{2[t]},\sigma_1^{2[t]},\boldsymbol{\beta}^{[t+1]})$ And $\lambda^{[t]} = \sigma_0^{2[t]}/\sigma_1^{2[t]}$.

Note that this amounts to updating phase E based on $\boldsymbol{\phi} = \left(\sigma_0^{2[t]},\sigma_1^{2[t]},\boldsymbol{\beta}^{[t+1]}{}'\right)'$ before having completed phase M, which is a technique specific to the so-called ECME variant of the algorithm.

We then conclude phase M, first by explaining:

$$\sigma_1^{2[t+1]} = \mathrm{E}\left(\mathbf{u}'\mathbf{u} \mid \mathbf{y}, \sigma_u^{2[t]}, \sigma_e^{2[t]}, \boldsymbol{\beta}^{[t+1]}\right) / q \tag{4.87}$$

Since we reason conditionally on $\boldsymbol{\beta} = \boldsymbol{\beta}^{[t+1]}$, the expression for the variance of the conditional distribution of $\mathbf{u}$ reduces to

$$\mathrm{var}\left(\mathbf{u} \mid \mathbf{y}, \sigma_1^{2[t]}, \sigma_0^{2[t]}, \boldsymbol{\beta}^{[t+1]}\right) = \left(\mathbf{Z}'\mathbf{Z} + \lambda^{[t]}\mathbf{I}_q\right)^{-1} \sigma_0^{2[t]} \tag{4.88}$$

and, substituting into (4.85), we have:

$$\sigma_k^{2[t+1]} = \left[\hat{\mathbf{u}}^{[t+1]'}\hat{\mathbf{u}}^{[t+1]} + \mathrm{tr}\left(\mathbf{Z}'\mathbf{Z} + \lambda^{[t]}\mathbf{I}_q\right)^{-1} \sigma_0^{2[t]}\right] / q_k . \tag{4.89}$$

By differentiating (4.80) with respect to $\sigma_0^2$, and setting them to zero, we get:

$$\sigma_0^{2[t+1]} = \left\{\hat{\mathbf{e}}^{[t+1]'}\hat{\mathbf{e}}^{[t+1]} + \mathrm{tr}\left[\mathbf{Z}\left(\mathbf{Z}'\mathbf{Z} + \lambda^{[t]}\mathbf{I}_q\right)^{-1}\mathbf{Z}'\right]\sigma_0^{2[t]}\right\} / N ,$$

Now $\hat{\mathbf{e}}^{[t+1]} = \mathbf{y} - \mathbf{X}\boldsymbol{\beta}^{[t+1]} - \mathrm{E}(\mathbf{u} \mid \mathbf{y}, \sigma_u^{2[t]}, \sigma_e^{2[t]}, \boldsymbol{\beta}^{[t+1]}) = \mathbf{y} - \mathbf{T}\hat{\boldsymbol{\theta}}^{[t+1]}$.

This expression simplifies again in view of relation (4.77a) and that

$$\mathrm{tr}\left[\left(\mathbf{Z}'\mathbf{Z} + \lambda^{[t]}\mathbf{I}_q\right)^{-1}\mathbf{Z}'\mathbf{Z}\right] = q - \lambda^{[t]}\,\mathrm{tr}\left[\left(\mathbf{Z}'\mathbf{Z} + \lambda^{[t]}\mathbf{I}_q\right)^{-1}\right],$$

hence

$$\begin{aligned} \sigma_0^{2[t+1]} = {} & \{\mathbf{y}'\mathbf{y} - \hat{\boldsymbol{\theta}}^{[t]'}\mathbf{T}'\mathbf{y} - \lambda^{[t]}\hat{\mathbf{u}}^{[t]'}\hat{\mathbf{u}}^{[t]} \\ & + \left(q - \lambda^{[t]}\,\mathrm{tr}\left[\left(\mathbf{Z}'\mathbf{Z} + \lambda^{[t]}\mathbf{I}_q\right)^{-1}\right]\right)\sigma_0^{2[t]}\} / N \end{aligned} . \tag{4.90}$$

The difference between ML and REML is therefore clearly apparent at the level of the EM algorithm; the calculations will be less tedious to perform with ML since it is no longer necessary to have the complete inverse of the equations of the mixed model but simply the random part.

### 213. “Scaled” EM

The basic idea lies in the standardization of random effects. In the case of a single factor, this amounts to writing the model in the form: $\mathbf{y} = \mathbf{X}\boldsymbol{\beta} + \sigma_1\mathbf{Z}\mathbf{u}^* + \mathbf{e}$ with $\mathbf{u}^* \sim \mathcal{N}(\mathbf{0}, \mathbf{I}_q)$, the rest being unchanged. If we define the complete data by $\mathbf{x} = \left(\mathbf{y}', \boldsymbol{\beta}', \mathbf{u}^{*'}\right)'$, we have $\mathrm{p}(\mathbf{x} \mid \boldsymbol{\phi}) \propto \mathrm{p}(\mathbf{e} \mid \boldsymbol{\phi})$ since the density $\mathrm{p}\left(\boldsymbol{\beta}, \mathbf{u}^*\right)$ is uninformative with respect to the parameters. At phase E, the function $\mathrm{Q}\left(\boldsymbol{\phi}; \boldsymbol{\phi}^{[t]}\right)$ is therefore written:

$$-2\mathrm{Q}\left(\boldsymbol{\phi}; \boldsymbol{\phi}^{[t]}\right) = N \ln 2\pi + N \ln \sigma_0^2 + \mathrm{E}_c^{[t]}\left(\mathbf{e}'\mathbf{e}\right) / \sigma_0^2 \tag{4.91}$$

In phase M, it follows by derivation:

$$\frac{\partial\left(-2\mathrm{Q}\right)}{\partial\sigma_0^2} = \frac{N}{\sigma_0^2} - \frac{\mathrm{E}_c^{[t]}\left(\mathbf{e}'\mathbf{e}\right)}{\sigma_0^4},$$

$$\frac{\partial\left(-2\mathrm{Q}\right)}{\partial\sigma_1} = \frac{1}{\sigma_0^2}\frac{\partial\,\mathrm{E}_c^{[t]}\left(\mathbf{e}'\mathbf{e}\right)}{\partial\sigma_1} = -\frac{2\,\mathrm{E}_c^{[t]}\left(\mathbf{e}'\mathbf{Z}\mathbf{u}^*\right)}{\sigma_0^2}.$$

Therefore, nothing formally changes for updating $\sigma_0^2$. However, with respect to $\sigma_1$, setting the derivative to zero leads to the following expression:

$$\sigma_1^{[t+1]} = \frac{\mathrm{E}_c^{[t]}\left[\left(\mathbf{y}-\mathbf{X}\boldsymbol{\beta}\right)'\mathbf{Z}\mathbf{u}^*\right]}{\mathrm{E}_c^{[t]}\left(\mathbf{u}^{*\prime}\mathbf{Z}'\mathbf{Z}\mathbf{u}^*\right)} \tag{4.92}$$

whose form is tantamount to a regression coefficient.

As before, the numerator and denominator of (4.90) can be expressed using the ingredients of the Henderson mixed model equations, i.e., ignoring the subscript $t$ to simplify the notation:

$$\mathrm{E}_c^{[t]}\left[\left(\mathbf{y}-\mathbf{X}\boldsymbol{\beta}\right)'\mathbf{Z}\mathbf{u}^*\right] = \left(\mathbf{y}-\mathbf{X}\hat{\boldsymbol{\beta}}\right)'\mathbf{Z}\hat{\mathbf{u}}^* - \mathrm{tr}\left(\mathbf{X}'\mathbf{Z}\tilde{\mathbf{C}}_{u\beta}\right)\sigma_0^2, \tag{4.93a}$$

$$\mathrm{E}_c^{[t]}\left(\mathbf{u}^{*}{}'\mathbf{Z}'\mathbf{Z}\mathbf{u}^*\right) = \hat{\mathbf{u}}^{*}{}'\mathbf{Z}'\mathbf{Z}\hat{\mathbf{u}}^* + \mathrm{tr}\left(\mathbf{Z}'\mathbf{Z}\tilde{\mathbf{C}}_{uu}\right)\sigma_0^2, \tag{4.93b}$$

Actually $\hat{\boldsymbol{\beta}}$ and $\hat{\mathbf{u}}^*$ are solutions to the system:

$$\begin{bmatrix} \mathbf{X}'\mathbf{X} & \mathbf{X}'\mathbf{Z}\sigma_1 \\ \mathbf{Z}'\mathbf{X}\sigma_1 & \mathbf{Z}'\mathbf{Z}\sigma_1^2 + \mathbf{I}_q\sigma_0^2 \end{bmatrix} \begin{bmatrix} \hat{\boldsymbol{\beta}} \\ \hat{\mathbf{u}}^* \end{bmatrix} = \begin{bmatrix} \mathbf{X}'\mathbf{y} \\ \sigma_1\mathbf{Z}'\mathbf{y} \end{bmatrix}$$

and $\tilde{\mathbf{C}} = \begin{bmatrix} \tilde{\mathbf{C}}_{\beta\beta} & \tilde{\mathbf{C}}_{\beta u} \\ \tilde{\mathbf{C}}_{u\beta} & \tilde{\mathbf{C}}_{uu} \end{bmatrix} = \begin{bmatrix} \mathbf{X}'\mathbf{X} & \mathbf{X}'\mathbf{Z}\sigma_1 \\ \mathbf{Z}'\mathbf{X}\sigma_1 & \mathbf{Z}'\mathbf{Z}\sigma_1^2 + \mathbf{I}_q\sigma_0^2 \end{bmatrix}^{-}$.

We can also solve the mixed model equations in their usual form (see 4.70) and then calculate $\hat{\mathbf{u}}^* = \hat{\mathbf{u}}/\sigma_1$, $\tilde{\mathbf{C}}_{\beta u} = \mathbf{C}_{\beta u}/\sigma_1$ and $\tilde{\mathbf{C}}_{uu} = \mathbf{C}_{uu}/\sigma_1^2$.

This normalized effects algorithm also differs from the classical quadratic algorithm in its performance. This comparison was made by Foulley and Quaas (1995) in the case of a balanced analysis of variance model with one random factor (here, the half-siblings). While the classical algorithm is very slow for small values of the ratio $R^2 = n/\left(n+\alpha\right)$ ($\alpha$ here denoting the ratio $\sigma_0^2/\sigma_1^2$), for example $R^2 = 1/4$ ($n = 5$; $\alpha = 15$), and much faster for large values, for example $R^2 = 0.95$ ( $n = 285$ , $\alpha = 15$; $n = 1881$ , $\alpha = 99$ ) , the trend is completely opposite with regard to normalized EM (see Fig. 1).

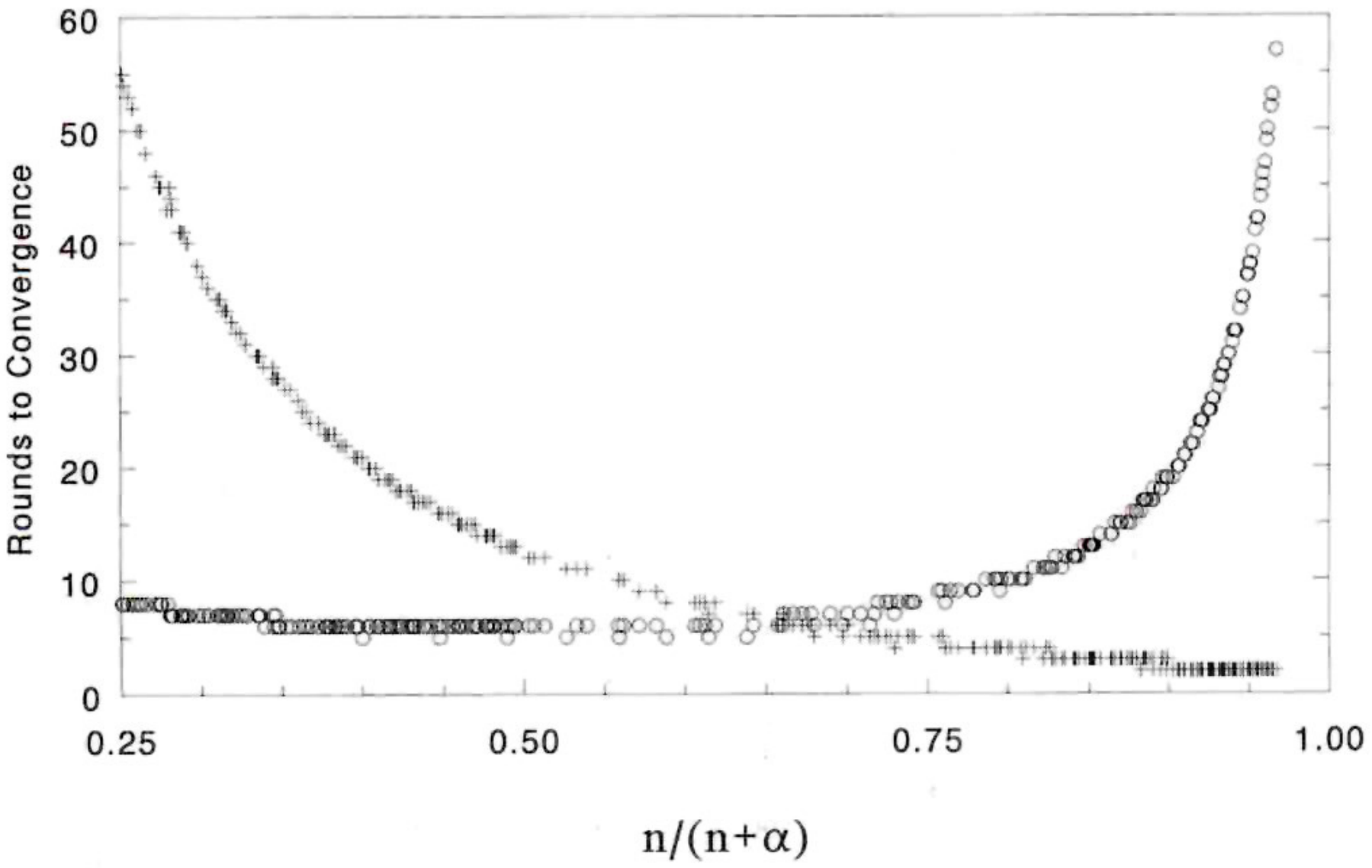

Fig1. Speed of convergence (number of iterations) for classical EM (crosses) and “Scaled” (circles) algorithms in a device of 100 families of half-brothers of the same size (n) as a function of the ratio $R^2 = n / (n + \alpha)$ where $\alpha = \sigma_0^2 / \sigma_1^2$ is the ratio of the residual variance to the variance between families.

These authors also showed that, just as with classical EM, the iterations remain within the parametric space. This idea of standardizing random effects, already present in Anderson and Aitkin (1985), was taken up and then generalized by Meng and van Dyk (1998) to the case where the variance-covariance matrix of the random effects is no longer diagonal: see also Wolfinger and Tobias (1998). Finally, the preceding algorithm can be easily adapted to the case of ML estimation (Foulley, 1997).

Scaling random effects turns out to be also an efficient device to make models more parsimonious as e.g. to reduce the dimensionality of models with large covariance structures. An illustration is presented in Foulley, Hebert and Quaas (1994) and Robert, Foulley and Ducrocq (1995ab) for models of genotype-environment interactions.

## 214. Heterogeneous Variances

In mixed models, homogeneity of variance components is generally assumed $\mathbf{G}$, $\mathbf{R}$ but this assumption is neither essential nor, moreover, is often contradicted by experimental data. Thus, in a family genetic analysis, $\left(\sigma_1^2\right)$ both between-families and within-families variances $\left(\sigma_0^2\right)$ frequently depend on the environmental conditions in which individuals are raised. The same applies to a longitudinal analysis with a random coefficient model, where the elements of the matrix $\mathbf{G}$ ( $g_{00}$ e.g., variance of the intercept; $g_{11}$ variance of the slopes; $g_{01}$ covariance between the slope and the intercept) will differ according to certain characteristics of the individuals (e.g., sex, treatment, socioeconomic status, etc.).

This phenomenon, known as heteroscedasticity, can be dealt with in a mixed model through a formalization of the following type:

$$\mathbf{y}_i = \mathbf{X}_i\boldsymbol{\beta} + \sigma_{1,i}\mathbf{Z}_i\mathbf{u}^* + \mathbf{e}_i \tag{4.94}$$

where $\mathbf{y}_i = \left\{y_{ij}\right\}$ is the vector $\left(n_i \text{ x } 1\right)$ of observations in the stratum $i = 1, 2, ..., I$ ; $\boldsymbol{\beta}$ is the vector $\left(p \text{ x } 1\right)$ of fixed effects associated with the $\left(n_i \text{ x } p\right)$ covariate matrix $\mathbf{X}_i$. As in the formulation of normalized EM, the contribution of random effects is expressed in the form $\sigma_{1,i}\mathbf{Z}_i\mathbf{u}^*$ where $\mathbf{u}^*$ is a vector of standardized random effects, the $\mathbf{Z}_i$ corresponding incidence $\left(n_i \text{ x } q\right)$ matrix, and $\sigma_{1,i}$ is the square root of the u component of the variance, the value of which depends on the $i$ population stratum. Furthermore, the classic assumptions about the distributions are made, namely: $\mathbf{u}^* \sim \mathcal{N}(\mathbf{0}, \mathbf{I}_q)$ (geneticists replace the identity matrix $\mathbf{I}_q$ with a kinship matrix $\mathbf{A}$ ), $\mathbf{e}_i \sim \mathcal{N}(\mathbf{0}, \sigma_{0,i}^2\mathbf{I}_{n_i})$ and $\mathrm{E}(\mathbf{u}^*\mathbf{e}_i^{'}) = \mathbf{0}, \forall i$.

When stratification is simple (a single factor, for example), model (4.94) can be approached as such. In fact, as soon as several factors are involved in heteroscedasticity, it becomes desirable to model their influence on the variance components $\left(\sigma_{0,i}^2, \sigma_{1,i}^2\right)$. One of the simplest ways to proceed is to use a generalized linear structural model involving the logarithmic link function (Leonard, 1975; Aitkin, 1987; Nair and Pregibon, 1988; Foulley et al., 1992; Verbyla, 1993). As Robert (1996) clearly demonstrated in the study of mixtures, it can be advantageous, for numerical reasons, to replace a parameterization of the two variances with a parameterization involving one of them, the easiest to estimate (here $\sigma_{0,i}^2$ ), and the ratio of the other to it (here, we take the ratio of the standard deviations $\tau_i = \sigma_{1,i} / \sigma_{0,i}$). We then write, following Foulley's example (1997):

$$\ln \sigma_{0,i}^2 = \mathbf{p}_i^{'} \boldsymbol{\delta} , \tag{4.95a}$$

$$\ln \tau_i = \mathbf{h}_i^{'} \boldsymbol{\lambda} , \tag{4.95b}$$

where $\boldsymbol{\delta}$ is the vector $(r \,\mathrm{x}\, 1)$ of real coefficients of the $r$ explanatory variables $\mathbf{p}_i$ influencing the logarithm of the residual variance relative to the stratum $i$; similarly for the vector $\boldsymbol{\lambda}$ $(s \,\mathrm{x}\, 1)$ coefficients of the explanatory variables $\mathbf{h}_i$ of the logarithm of the ratio $\tau_i$ of standard deviations.

If we set $\boldsymbol{\phi} = (\boldsymbol{\delta}', \boldsymbol{\lambda}')'$ and $\mathbf{x} = (\boldsymbol{\beta}', \mathbf{u}^{*}{'})'$, phase E leads, as before, to:

$$-2\mathrm{Q}\left(\boldsymbol{\phi}; \boldsymbol{\phi}^{[t]}\right) = N \ln 2\pi + \sum_{i=1}^{I} n_i \ln \sigma_{0,i}^2 + \sum_{i=1}^{I} \mathrm{E}_c^{[t]} \left(\mathbf{e}_i^{'} \mathbf{e}_i\right) / \sigma_{0,i}^2 , \tag{4.96}$$

where $\mathbf{e}_i = \mathbf{y}_i - \mathbf{X}_i \boldsymbol{\beta} - \tau_i \sigma_{0,i} \mathbf{Z}_i \mathbf{u}^{*}$.

In the absence of an explicit expression of the maxima, we resort to a "gradient-EM" version of the algorithm via, for example, the Newton-Raphson formula (see 4.54),

$$-\ddot{\mathrm{Q}}(\boldsymbol{\phi}; \boldsymbol{\phi}^{[t]}) \Big|_{\boldsymbol{\phi} = \boldsymbol{\phi}^{[t;k]}} \left(\boldsymbol{\phi}^{[t;k+1]} - \boldsymbol{\phi}^{[t;k]}\right) = \dot{\mathrm{Q}}(\boldsymbol{\phi}; \boldsymbol{\phi}^{[t]}) \Big|_{\boldsymbol{\phi} = \boldsymbol{\phi}^{[t;k]}} .$$

Having calculated the first and second partial derivatives with respect to the parameters (see Appendix IV-C), the system of equations to be solved can be put into the following iterative form:

$$\begin{bmatrix} \mathbf{P}'\mathbf{W}_{\delta\delta}\mathbf{P} & \mathbf{P}'\mathbf{W}_{\delta\lambda}\mathbf{H} \\ \mathbf{H}'\mathbf{W}_{\lambda\delta}\mathbf{P} & \mathbf{H}'\mathbf{W}_{\lambda\lambda}\mathbf{H} \end{bmatrix}_{\boldsymbol{\phi} = \boldsymbol{\phi}^{[t;k]}} \begin{bmatrix} \boldsymbol{\Delta\delta} \\ \boldsymbol{\Delta\lambda} \end{bmatrix}^{[t,k+1]} = \begin{bmatrix} \mathbf{P}'\mathbf{v}_{\delta} \\ \mathbf{H}'\mathbf{v}_{\lambda} \end{bmatrix}_{\boldsymbol{\phi} = \boldsymbol{\phi}^{[t;k]}} \tag{4.97}$$

Letting

$$\boldsymbol{\Delta\delta}^{[t,k+1]} = \boldsymbol{\delta}^{[t,k+1]} - \boldsymbol{\delta}^{[t,k]} ; \boldsymbol{\Delta\lambda}^{[t,k+1]} = \boldsymbol{\lambda}^{[t,k+1]} - \boldsymbol{\lambda}^{[t,k]}$$

$$\mathbf{P}'_{(r \mathrm{x} I)} = (\mathbf{p}_1, \mathbf{p}_2, ..., \mathbf{p}_i, ..., \mathbf{p}_I) ; \; \mathbf{H}'_{(s \mathrm{x} I)} = (\mathbf{h}_1, \mathbf{h}_2, ..., \mathbf{h}_i, ..., \mathbf{h}_I) .$$

The elements are $\mathbf{v}_{\lambda}, \mathbf{v}_{\alpha}$ written, ignoring the subscripts $[t,k]$ to simplify the notation:

$$\mathbf{v}_{\delta (I \mathrm{x} 1)} = \left\{ v_{\delta,i} = ½ \left( \sigma_{0,i}^{-2} \, \mathrm{E}_c \left[ (\mathbf{y}_i - \mathbf{X}_i \boldsymbol{\beta})' \mathbf{e}_i \right] - n_i \right) \right\} , \tag{4.98a}$$

$$\mathbf{v}_{\lambda (I \mathrm{x} 1)} = \left\{ v_{\lambda,i} = \tau_i \sigma_{0,i}^{-1} \, \mathrm{E}_c \left( \mathbf{u}^{*}{'} \mathbf{Z}_i^{'} \mathbf{e}_i \right) \right\} . \tag{4.98b}$$

The weighting matrices $\mathbf{W}_{\delta\delta}$, $\mathbf{W}_{\delta\lambda} = \mathbf{W}_{\lambda\delta}$ and $\mathbf{W}_{\lambda\lambda}$ are diagonal matrices $(I \text{ x } I)$ whose elements can be expressed as:

$$w_{\delta\delta,ii} = ½\sigma_{0,i}^{-2}\left\{\mathrm{E}_c\left[(\mathbf{y}_i - \mathbf{X}_i\boldsymbol{\beta})'(\mathbf{y}_i - \mathbf{X}_i\boldsymbol{\beta})\right] - \tau_i\sigma_{0,i}\,\mathrm{E}_c\left[(\mathbf{y}_i - \mathbf{X}_i\boldsymbol{\beta})'\mathbf{Z}_i\mathbf{u}^*\right]/2\right\}, \quad \text{(4.99 a)}$$

$$w_{\delta\lambda,ii} = ½\tau_i\sigma_{0,i}^{-1}\,\mathrm{E}_C\left[(\mathbf{y}_i - \mathbf{X}_i\boldsymbol{\beta})'\mathbf{Z}_i\mathbf{u}^*\right], \quad \text{(4.99b)}$$

$$w_{\lambda\lambda,ii} = \tau_i\left\{2\tau_i\,\mathrm{E}_c\left(\mathbf{u}^{*}{}'\mathbf{Z}_i'\mathbf{Z}_i\mathbf{u}^*\right) - \sigma_{0,i}^{-1}\,\mathrm{E}_c\left[(\mathbf{y}_i - \mathbf{X}_i\boldsymbol{\beta})'\mathbf{Z}_i\mathbf{u}^*\right]\right\}. \quad \text{(4.99 c)}$$

All the elements described in (4.98abc) and (4.99abc) can be easily obtained from the ingredients of the Henderson mixed model equations, that is, by setting $S_{i,\varepsilon\varepsilon} = (\mathbf{y}_i - \mathbf{X}_i\boldsymbol{\beta})'(\mathbf{y}_i - \mathbf{X}_i\boldsymbol{\beta})$; $S_{i,\varepsilon u} = (\mathbf{y}_i - \mathbf{X}_i\boldsymbol{\beta})'\mathbf{Z}_i\mathbf{u}^*$ and $S_{i,uu} = \mathbf{u}^{*}{}'\mathbf{Z}_i'\mathbf{Z}_i\mathbf{u}^*$,

$$\hat{S}_{i,\varepsilon\varepsilon} = \mathrm{E}_c\left(S_{i,\varepsilon\varepsilon}\right) = \left(\mathbf{y}_i - \mathbf{X}_i\hat{\boldsymbol{\beta}}\right)'\left(\mathbf{y}_i - \mathbf{X}_i\hat{\boldsymbol{\beta}}\right) + \mathrm{tr}\left(\mathbf{X}_i'\mathbf{X}_i\mathbf{C}_{\beta\beta}\right), \quad \text{(4.100a)}$$

$$\hat{S}_{i,\varepsilon u} = \mathrm{E}_c\left(S_{i,\varepsilon u}\right) = \left(\mathbf{y}_i - \mathbf{X}_i\hat{\boldsymbol{\beta}}\right)'\mathbf{Z}_i\hat{\mathbf{u}}^* + \mathrm{tr}\left(\mathbf{Z}_i'\mathbf{X}_i\mathbf{C}_{\beta u}\right), \quad \text{(4.100b)}$$

$$\hat{S}_{i,uu} = \mathrm{E}_c\left(S_{i,uu}\right) = \hat{\mathbf{u}}^{*}{}'\mathbf{Z}_i'\mathbf{Z}_i\hat{\mathbf{u}}^* + \mathrm{tr}\left(\mathbf{Z}_i'\mathbf{Z}_i\mathbf{C}_{uu}\right), \quad \text{(4.100c)}$$

where the equations of the mixed model are written $\left(\sum_{i=1}^{I}\sigma_{0,i}^{-2}\mathbf{T}_i'\mathbf{T}_i + \boldsymbol{\Sigma}^{-}\right)\hat{\boldsymbol{\theta}} = \sum_{i=1}^{I}\sigma_{0,i}^{-2}\mathbf{T}_i'\mathbf{y}_i$ with $\mathbf{T}_i = \left(\mathbf{X}_i, \tau_i\sigma_{0,i}\mathbf{Z}_i\right)$, $\boldsymbol{\theta} = \left(\boldsymbol{\beta}', \mathbf{u}^{*}{}'\right)'$, $\boldsymbol{\Sigma}^{-} = \begin{pmatrix} \mathbf{0} & \mathbf{0} \\ \mathbf{0} & \mathbf{A}^{-1} \end{pmatrix}$ and the terms $\mathbf{C}_{\beta\beta}$, $\mathbf{C}_{\beta u}$ and $\mathbf{C}_{uu}$ are the blocks thus indexed in the inverse of the coefficient matrix.

We can also develop a Fisher scoring version of this algorithm by exploiting the fact that $\mathrm{E}_{\mathbf{y}}\left[\mathrm{E}(S \mid \mathbf{y}, \boldsymbol{\phi})\right] = \mathrm{E}(S)$ its expression is particularly simple in the cases discussed here.

$$\overline{w}_{\delta\delta,ii} = ½\left[n_i + \tau_i^2\,\mathrm{tr}\left(\mathbf{A}\mathbf{Z}_i'\mathbf{Z}_i\right)/2\right],$$

$$\overline{w}_{\delta\lambda,ii} = \tau_i^2\,\mathrm{tr}\left(\mathbf{A}\mathbf{Z}_i'\mathbf{Z}_i\right)/2,$$

$$\overline{w}_{\lambda\lambda,ii} = \tau_i^2\,\mathrm{tr}\left(\mathbf{A}\mathbf{Z}_i'\mathbf{Z}_i\right).$$

In the case of a single discrete random factor, the matrix $\mathbf{Z}_i'\mathbf{Z}_i$ is diagonal and, $\mathbf{A}$ has diagonal unit elements, $\mathrm{tr}\left(\mathbf{A}\mathbf{Z}_i'\mathbf{Z}_i\right) = n_i$ so that all these weights simplify into $\overline{w}_{\delta\delta,ii} = ½n_i\left(1 + \tau_i^2/2\right)$; $\overline{w}_{\delta\lambda,ii} = n_i\tau_i^2/2$ and $\overline{w}_{\lambda\lambda,ii} = n_i\tau_i^2$.

An important task will be the selection of covariates $\mathbf{P}$ and $\mathbf{H}$ models (4.95ab) of log variances, for example via a likelihood ratio test. The comparisons implemented in this regard must be made with a $\mathbf{X\beta}$ fixed expectation structure; this structure will then be selected with a fixed variance-covariance structure, or better yet, using a robust method such as that of Liang and Zeger (1986) in a repeated data situation.

Other sub-models of variances can be considered and tested. Indeed, it is important to bear in mind the difficulty of accurately estimating variances, particularly the u components, if one does not have an appropriate setup and a sufficiently large sample; hence the interest, or even the necessity, of parsimonious models. In this regard, one can cite a $\tau_i = \sigma_{1,i} / \sigma_{0,i}$ constant ratio model (Foulley,1997), or even a model with a constant u component, both of which are variants of a more general model of the form $\sigma_{1,i} / \sigma_{0,i}^{b} = \text{cst}$ (Foulley et al., 1998).

For example, the model $\ln \sigma_{1,i}^{2} = \mathbf{p}_i^{'} \boldsymbol{\delta}$ and $\sigma_{1,i} = C\text{st}$ leads to the system (Foulley et al, 1990):

$$\left( \mathbf{P}' \mathbf{W}_{\delta\delta} \mathbf{P} \right) \boldsymbol{\Delta\delta} = \mathbf{P}' \mathbf{v}_{\delta} \tag{4.101}$$

where

$$\mathbf{v}_{\delta (I \text{x} 1)} = \left\{ v_{\delta,i} = ½ \left[ \sigma_{0,i}^{-2} \, \text{E}_c \left( \mathbf{e}_i^{'} \mathbf{e}_i \right) - n_i \right] \right\}, \tag{4.102a}$$

$$w_{\delta\delta,ii} = ½ \sigma_{0,i}^{-2} \, \text{E}_c \left( \mathbf{e}_i^{'} \mathbf{e}_i \right) \tag{4.102b}$$

and

$$\overline{w}_{\delta\delta,ii} = ½ n_i \tag{4.102c}$$

## 22. Multi-correlated factor model

### 221. EMO

The case of several uncorrelated random factors does not pose any difficulty and follows from a direct generalization of the case of a single factor (see §211). The model considered here is written:

$$\mathbf{y} = \mathbf{X}\boldsymbol{\beta} + \mathbf{Z}\mathbf{u} + \mathbf{e}$$

where the random effects vector $\mathbf{u}$ and the incidence matrix $\mathbf{Z}$ are the concatenations respectively of the incidence vectors $\mathbf{u}_k$ and matrices $\mathbf{Z}_k$ relating to the $K$ elementary factors $k = 1, 2, ..., K$ :

$$\mathbf{u}_{(q_+ \text{x} 1)} = \left( \mathbf{u}_1^{'}, \mathbf{u}_2^{'}, ..., \mathbf{u}_k^{'}, ..., \mathbf{u}_K^{'} \right)' ; \; \mathbf{Z}_{(N \text{x} q_+)} = \left( \mathbf{Z}_1, \mathbf{Z}_2, ..., \mathbf{Z}_k, ..., \mathbf{Z}_K \right).$$

As usual, under this model, one has $\mathrm{E}(\mathbf{y}) = \mathbf{X}\boldsymbol{\beta}$, $\mathbf{V} = \mathbf{ZGZ}' + \mathbf{R}$ where $\mathrm{Var}(\mathbf{u}) = \mathbf{G}$, $\mathrm{Var}(\mathbf{e}) = \mathbf{R}$ and $\mathrm{Cov}(\mathbf{u}, \mathbf{e}') = \mathbf{0}$.

We restrict ourselves here to the class of models whose coefficients $\mathbf{u}_k$ have the same number of elements $q_k = q, \forall k$ and whose variance-covariance matrix $\mathbf{G}$ is written, for example, for $K = 2$ :

$\mathbf{G} = \mathrm{Var}\begin{pmatrix} \mathbf{u}_1 \\ \mathbf{u}_2 \end{pmatrix} = \begin{pmatrix} \sigma_{11}\mathbf{I}_q & \sigma_{12}\mathbf{I}_q \\ \sigma_{12}\mathbf{I}_q & \sigma_{22}\mathbf{I}_q \end{pmatrix} = \mathbf{G}_0 \otimes \mathbf{I}_q$ Or $\mathbf{G}_0 = \begin{pmatrix} \sigma_{11} & \sigma_{12} \\ \sigma_{12} & \sigma_{22} \end{pmatrix}$ and, in general, $\mathbf{G} = \mathbf{G}_0 \otimes \mathbf{A}$ with $\mathbf{G}_0 = \{\sigma_{kl}\}$ for $k, l = 1, 2, ..., K$ and $\mathbf{A}_q = \mathbf{I}_q$ if the experimental units ( $i = 1, 2, ..., q$ ; individuals, families) supporting the $q$ elements of each of the vectors $\mathbf{u}_k$ are independent.

For each of them, the model is written:

$$\mathbf{y}_i = \mathbf{X}_i\boldsymbol{\beta} + \mathbf{Z}_i\mathbf{u}_i + \mathbf{e}_i \qquad \text{(4.1 03)}$$

Or $\mathbf{y}_i = \{y_{ij}\}; j = 1, ..., n_i$ is the vector of $n_i$ observations $y_{ij}$ made on the experimental unit $i$ .

Here $\mathbf{u}_{i(K \mathrm{x} 1)} = (u_{i1}, u_{i2}, ..., u_{ik}, ..., u_{iK})'$ and $\mathbf{Z}_{i(n_i x K)} = [\mathbf{Z}_{i1}, \mathbf{Z}_{i2}, ..., \mathbf{Z}_{ik}, ..., \mathbf{Z}_{iK}]$ so well that $\mathbf{u}_{i(K \mathrm{x} 1)} \sim \mathcal{N}(\mathbf{0}, \mathbf{G}_0)$ and $\mathbf{e}_i = \{e_{ij}\} \sim \mathcal{N}(\mathbf{0}, \mathbf{R}_i)$ with $\mathbf{R} = \oplus_{i=1}^{q} \mathbf{R}_i$ .

In the simplest case of homogeneous and independent residuals, $\mathbf{R}_i = \sigma_0^2 \mathbf{I}_{n_i}$ but other structures are conceivable such as, for example, for longitudinal data, an autoregressive structure or a stationary continuous time process of exponential type: $\mathbf{R}_i = \sigma_0^2 \mathbf{H}_i$ with $\mathrm{h}_{i,jj'} = f\left(\rho, \left|t_{ij} - t_{ij'}\right|\right)$ .

If we define as $\mathbf{g}_0 = \mathrm{vech}(\mathbf{G}_0)$ the $\mathbf{r}$ vector of parameters involved in, $\mathbf{R}$ e.g., $\mathbf{r} = \sigma_0^2$ or $\mathbf{r} = (\sigma_0^2, \rho)'$ , $\boldsymbol{\phi} = (\mathbf{g}_0', \mathbf{r}')'$ and $\mathbf{x} = (\boldsymbol{\beta}', \mathbf{u}', \mathbf{e}')'$ , we have, as in the case of a single random factor,

$$\mathrm{L}(\boldsymbol{\phi}; \mathbf{x}) = \mathrm{L}_0(\mathbf{r}; \mathbf{e}) + \mathrm{L}_1(\mathbf{g}_0; \mathbf{u}) + cst , \qquad \text{(4.104)}$$

and

$$, \mathrm{Q}\left(\boldsymbol{\phi}; \boldsymbol{\phi}^{[t]}\right) = \mathrm{Q}_0\left(\mathbf{r}; \boldsymbol{\phi}^{[t]}\right) + \mathrm{Q}_1\left(\mathbf{g}_0; \boldsymbol{\phi}^{[t]}\right) + cst \qquad \text{(4.10 5)}$$

with

$$-2\mathrm{Q}_0\left(\mathbf{r}; \boldsymbol{\phi}^{[t]}\right) = N \ln 2\pi + \ln|\mathbf{R}| + \mathrm{tr}\left[\mathbf{R}^{-1} \mathrm{E}_c^{[t]}(\mathbf{ee}')\right], \qquad \text{(4.106a)}$$

$$-2\mathrm{Q}_1(\mathbf{g}_0; \boldsymbol{\phi}^{[t]}) = qK \ln 2\pi + \ln|\mathbf{G}| + \mathrm{tr}\left[\mathbf{G}^{-1} \mathrm{E}_c^{[t]}(\mathbf{uu}')\right],$$

that is, given that $\mathbf{G} = \mathbf{G}_0 \otimes \mathbf{A}$

$$-2\mathrm{Q}_1(\mathbf{g}_0;\boldsymbol{\phi}^{[t]}) = qK\ln 2\pi + K\ln A + q\ln\left|\mathbf{G}_0\right| + \mathrm{tr}(\mathbf{G}_0^{-1}\boldsymbol{\Omega}^{[t]}) \qquad \text{(4.1 06b)}$$

where

$$\boldsymbol{\Omega}^{[t]}{}_{(K \mathrm{x} K)} = \left\{\varpi_{kl}^{[t]} = \mathrm{E}\left(\mathbf{u}_k^{'}\mathbf{A}^{-1}\mathbf{u}_l \mid \mathbf{y}, \boldsymbol{\gamma}^{[t]}\right)\right\}. \qquad \text{(4.107)}$$

In phase M, we maximize (4.106a) and (4.106b) with respect to $\mathbf{r}$ and respectively $\mathbf{g}$. By applying Anderson's Lemma 322 (1984; page 62), this leads to:

$$\sigma_0^{2[t+1]} = \mathrm{E}_c^{[t]}\left(\mathbf{e}'\mathbf{e}\right)/N = \left[\sum\nolimits_{i=1}^{N} \mathrm{E}_c^{[t]}\left(\mathbf{e}_i^{'}\mathbf{e}_i\right)\right]/N, \qquad \text{(4.108a)}$$

$$\mathbf{G}_{0*}^{[t+1]} = \boldsymbol{\Omega}^{[t]}/q. \qquad \text{(4.108b).}$$

We have limited ourselves here to the simple case where $\mathbf{R} = \sigma_0^2\mathbf{I}_N$, but we can also deal with more complex structures such as that of autoregression (cf Foulley, Jaffrézic and Robert, 2000).

As in the single-factor case, the expectation of the quadratic and bilinear forms appearing in (4.108ab) can be obtained from the equations of the Henderson mixed model, here, as an example $K = 2$:

$$\begin{bmatrix} \mathbf{X}'\mathbf{X} & \mathbf{X}'\mathbf{Z}_1 & \mathbf{X}'\mathbf{Z}_2 \\ \mathbf{Z}_1^{'}\mathbf{X} & \mathbf{Z}_1^{'}\mathbf{Z}_1 + \sigma_0^2\sigma_{11}^{-1}\mathbf{A}^{-1} & \mathbf{Z}_1^{'}\mathbf{Z}_2 + \sigma_0^2\sigma_{12}^{-1}\mathbf{A}^{-1} \\ \mathbf{Z}_2^{'}\mathbf{X} & \mathbf{Z}_2^{'}\mathbf{Z}_1 + \sigma_0^2\sigma_{12}^{-1}\mathbf{A}^{-1} & \mathbf{Z}_2^{'}\mathbf{Z}_2 + \sigma_0^2\sigma_{22}^{-1}\mathbf{A}^{-1} \end{bmatrix} \begin{bmatrix} \hat{\boldsymbol{\beta}} \\ \hat{\mathbf{u}}_1 \\ \hat{\mathbf{u}}_2 \end{bmatrix} = \begin{bmatrix} \mathbf{X}'\mathbf{y} \\ \mathbf{Z}_1^{'}\mathbf{y} \\ \mathbf{Z}_2^{'}\mathbf{y} \end{bmatrix} \qquad \text{(4.109)}$$

### 222. PX-EM

To implement this algorithm, Foulley and van Dyk (2000) introduce working parameters in the form here of an invertible real $\boldsymbol{\alpha} = \{\alpha_{kl}\}$ square matrix $(K \mathrm{x} K)$ such that the model X replaces the model O in (4.103).

$$\mathbf{y}_i = \mathbf{X}_i\boldsymbol{\beta} + \mathbf{Z}_i\boldsymbol{\alpha}\tilde{\mathbf{u}}_i + \mathbf{e}_i, \qquad \text{(4.110)}$$

or, in the form of writing by postman, $\mathbf{u}_k = \sum\nolimits_{l=1}^{K} \alpha_{kl}\mathbf{u}_l$.

Now the $\tilde{\mathbf{u}}_i$'s are such that $\tilde{\mathbf{u}}_{i(K\mathrm{x}1)} \sim \mathcal{N}(\mathbf{0}, \mathbf{G}_{0*})$ where $\mathbf{G}_{0*} = \boldsymbol{\alpha}^{-1}\mathbf{G}_0(\boldsymbol{\alpha}^{-1})'$, the law of the $\tilde{\mathbf{u}}_i$ appear in a way as a parametric extension of that of the $\mathbf{u}_i$. For the reference value $\boldsymbol{\alpha}_0 = \mathbf{I}_K$, the law of $\tilde{\mathbf{u}}_i(\boldsymbol{\alpha}_0)$ reduces to that of $\mathbf{u}_i$.

Let us set $\boldsymbol{\varphi} = \left[\boldsymbol{\phi}_*^{'}, (\mathrm{vec}\,\boldsymbol{\alpha})'\right]'$ with $\boldsymbol{\phi}_* = \left(\mathbf{g}_{0*}^{'}, \mathbf{r}_*^{'}\right)'$ and $\boldsymbol{\varphi}^{[t,0]} = \left[\left(\boldsymbol{\phi}_*^{[t]} = \boldsymbol{\phi}^{[t]}\right)', (\mathrm{vec}\,\boldsymbol{\alpha} = \mathrm{vec}\,\boldsymbol{\alpha}_0)'\right]'$.

Step E consists of the analytical expression of $\mathrm{Q}\left(\boldsymbol{\varphi};\boldsymbol{\varphi}^{[t,0]}\right)$. Working conditionally on the parameters of the law of $\tilde{\mathbf{u}}_i\left(\boldsymbol{\alpha}_0\right)$ offers the advantage of not changing anything in step E of the standard EM called EM0.

Maximizing $\mathrm{Q}_1\left(\mathbf{g}_{0*};\boldsymbol{\varphi}^{[t,0]}\right)$ with respect to is $\mathbf{g}_{0*}$ equivalent to maximizing under $\mathbf{g}_0$ EM0, i.e.

$$\mathbf{G}_{0*}^{[t+1]} = \boldsymbol{\Omega}^{[t]} / q, \tag{4.111}$$

where $\boldsymbol{\Omega}^{[t]}$ is the same as in (4.107).

Next, we maximize $\mathrm{Q}_0\left(\boldsymbol{\alpha},\mathbf{r}_*;\boldsymbol{\varphi}^{[t,0]}\right)$ the partial derivatives of which, with respect to the elements of, $\mathrm{vec}(\boldsymbol{\alpha})$ are written:

$$\frac{\partial \mathrm{Q}_0}{\partial \alpha_{kl}} = \sigma_0^{-2} \sum\nolimits_{i=1}^{I} \mathrm{E}\left[ \mathbf{u}_i^{'} \frac{\partial \boldsymbol{\alpha}}{\partial \alpha_{kl}} \mathbf{Z}_i^{'} \left( \mathbf{y}_i - \mathbf{X}_i \boldsymbol{\beta} - \mathbf{Z}_i \boldsymbol{\alpha} \tilde{\mathbf{u}}_i \right) | \mathbf{y}, \boldsymbol{\phi}_*^{[t]} = \boldsymbol{\phi}^{[t]}, \boldsymbol{\alpha} = \boldsymbol{\alpha}_0 \right],$$

where $\mathbf{R}_i = \sigma_0^2 \mathbf{I}_{n_i}$.

Solving these $K^2$ equations does not involve $\sigma_0^2$, and is reduced, at a given iteration, to solving the linear system $\mathbf{F}v\mathrm{ec}(\boldsymbol{\alpha}) = \mathbf{h}$, or more precisely

$$\sum\nolimits_{m=1}^{K} \sum\nolimits_{n=1}^{K} f_{kl,mn}^{[t]} \alpha_{mn}^{[t+1]} = h_{kl}^{[t]};\ k,l = 1,2,...,K, \tag{4.112}$$

for

$$f_{kl,mn}^{[t]} = \mathrm{tr}\left[ \mathbf{Z}_k^{'} \mathbf{Z}_m \mathrm{E}\left( \mathbf{u}_n \mathbf{u}_l^{'} \right) | \mathbf{y}, \boldsymbol{\varphi}^{[t,0]} \right], \tag{4.1 13a}$$

$$h_{kl}^{[t]} = \mathrm{tr}\left\{ \mathbf{Z}_k^{'} \mathrm{E}\left[ \left( \mathbf{y} - \mathbf{X}\boldsymbol{\beta} \right) \mathbf{u}_l^{'} \right] | \mathbf{y}, \boldsymbol{\varphi}^{[t,0]} \right\}. \tag{4.113b}$$

Let $\mathbf{T}_{kl} = \mathbf{Z}_k^{'} \mathbf{Z}_l$, $\mathbf{v}_{k_{(q \mathrm{x} 1)}} = \mathbf{Z}_k^{'} (\mathbf{y} - \mathbf{X}\boldsymbol{\beta})'$ and denote $\mathrm{E}_c(.)$ the conditional expectation given $\mathbf{y}, \boldsymbol{\varphi}^{[t,0]}$, the left-hand side which is symmetric is expressed by (example of $K = 2$):

| | 11 | 12 | 21 | 22 |
|---|---|---|---|---|
| 11 | $\mathrm{E}_c(\mathbf{u}_1'\mathbf{T}_{11}\mathbf{u}_1)$ | $\mathrm{E}_c(\mathbf{u}_1'\mathbf{T}_{11}\mathbf{u}_2)$ | $\mathrm{E}_c(\mathbf{u}_1'\mathbf{T}_{12}\mathbf{u}_1)$ | $\mathrm{E}_c(\mathbf{u}_1'\mathbf{T}_{12}\mathbf{u}_2)$ |
| 12 | | $\mathrm{E}_c(\mathbf{u}_2'\mathbf{T}_{11}\mathbf{u}_2)$ | $\mathrm{E}_c(\mathbf{u}_2'\mathbf{T}_{12}\mathbf{u}_1)$ | $\mathrm{E}_c(\mathbf{u}_2'\mathbf{T}_{12}\mathbf{u}_2)$ |
| 21 | | | $\mathrm{E}_c(\mathbf{u}_1'\mathbf{T}_{22}\mathbf{u}_1)$ | $\mathrm{E}_c(\mathbf{u}_1'\mathbf{T}_{22}\mathbf{u}_2)$ |
| 22 | | | | $\mathrm{E}_c(\mathbf{u}_2'\mathbf{T}_{22}\mathbf{u}_2)$ |

and the one on the right:

| | 11 | 12 | 21 | 22 |
|---|---|---|---|---|
| | $\mathrm{E}_c(\mathbf{u}_1'\mathbf{v}_1)$ | $\mathrm{E}_c(\mathbf{u}_2'\mathbf{v}_1)$ | $\mathrm{E}_c(\mathbf{u}_1'\mathbf{v}_2)$ | $\mathrm{E}_c(\mathbf{u}_2'\mathbf{v}_2)$ |

The corresponding calculations can be performed using the mixed model equations described earlier in (4.109), that is (ignoring the higher indices)

$$f_{kl,mn} = \mathrm{tr}\left[\mathbf{Z}_k^{'}\mathbf{Z}_m\left(\hat{\mathbf{u}}_n\hat{\mathbf{u}}_l^{'} + \sigma_0^2\mathbf{C}_{u_n u_l}\right)\right] \qquad \text{(4. 114a)}$$

$$h_{kl} = \hat{\mathbf{u}}_l^{'}\mathbf{Z}_k^{'}\mathbf{y} - \mathrm{tr}\left[\mathbf{Z}_k^{'}\mathbf{X}\left(\hat{\boldsymbol{\beta}}\hat{\mathbf{u}}_l^{'} + \sigma_0^2\mathbf{C}_{\beta u_l}\right)\right] \qquad \text{(4.114 b)}$$

where $\mathbf{Z}_k^{'}\mathbf{Z}_m$ is the block pertaining to the effects $\mathbf{u}_k$ and $\mathbf{u}_m$ in the coefficient matrix; $\mathbf{Z}_k^{'}\mathbf{X}$ is the block corresponding to $\mathbf{u}_k$ and $\boldsymbol{\beta}$ ; $\mathbf{C}_{u_k u_m}$ and $\mathbf{C}_{u_k\beta} = \mathbf{C}_{\beta u_k}^{'}$ are the homologous blocks in the inverse of the coefficient matrix; $\mathbf{Z}_k^{'}\mathbf{y}$ is the sub vector of the right-hand side pertaining to $\mathbf{u}_k$ ; $\hat{\boldsymbol{\beta}}$ and $\hat{\mathbf{u}}_k$ are the solutions in $\boldsymbol{\beta}$ and $\mathbf{u}_k$ . Knowing the matrix of coefficients $\boldsymbol{\alpha}^{[t+1]}$, we return to $\mathbf{G}_0$ via

$$\mathbf{G}_0^{[t+1]} = \boldsymbol{\alpha}^{[t+1]}\mathbf{G}_{0*}^{[t+1]}(\boldsymbol{\alpha}^{[t+1]})'. \qquad \text{(4.115)}$$

Finally, as far as $\sigma_0^2$ is concerned, maximizing $\mathrm{Q}_0\left(\boldsymbol{\alpha}, \sigma_0^2 \mid \boldsymbol{\varphi}^{[t,0]}\right)$ leads to:

$$\sigma_0^{2[t+1]} = \mathrm{E}\left(\mathbf{e}'\mathbf{e} \mid \mathbf{y}, \boldsymbol{\varphi}^{[t,0]}\right) / N, \qquad \text{(4.116)}$$

the residual $\mathbf{e}$ being adjusted as a function of $\boldsymbol{\alpha}^{[t+1]}$ via $\mathbf{y}_i - \mathbf{X}_i\boldsymbol{\beta} - \mathbf{Z}_i\boldsymbol{\alpha}^{[t+1]}\tilde{\mathbf{u}}_i$. A quick method consists of a conditional maximization based on $\boldsymbol{\alpha} = \mathbf{I}_K$ which gives back the classical EMO formula.

In any case, the number of iterations required for convergence to a given precision is considerably reduced compared to the standard EM0 version of the algorithm, by a factor of approximately 3 to 4, as shown in Foulley and vanDyk (2000) Figure 2 relating to the variance of the intercept in the analysis of growth data from Pothoff and Roy in 11 girls and 16 boys taken at 4 ages with 9 missing data points.

As in this simple example, most applications of the multivariate linear mixed model dealt with longitudinal data see e.g Laird et al (1987), Lindstrom and Bates (1988) among others, but it nevertheless remains a very active area of research especially due to its connection with stochastic processes (Chevalier, 2019). In that case, the SAEM had to be modified to correct some defects as its sensibility to initial values and convergence to local maxima via a simulated annealing technique.

Diffey et al (2017) introduced another approach version of PX-EM for linear mixed models with a faster rate of convergence. Meyer (2008) also showed a better rate of convergence by combining in the early-stage PX-EM with the Average Information (AI) algorithm.

The EM algorithm is particularly well-suited for calculating maximum likelihood estimates of variance components in linear mixed models. It enables estimation via both maximum likelihood (ML) and restricted maximum likelihood (REML), yielding very simple expressions in both cases. A major advantage is that it ensures parameter estimates remain within the admissible parameter space. Its flexibility allows for easy adaptation to more complex scenarios, such as those involving heterogeneous variances described by structural log-linear models (see applications by Robert-Granié et al, (1997,1999, 2002). Furthermore, its performance can be significantly enhanced by standardizing random effects—or, more generally, by employing a parameterized expansion technique, a highly promising approach that also encompasses stochastic variants. To that respect and for a model very similar to the one presented in (110), van Dyk and Meng (2002) propose an affine transformation of the random effects, which they incorporate into a data-augmentation algorithm by defining Gaussian prior distributions for the transformed parameters. When compared to the standard procedure across several examples, this algorithm proves to be extremely efficient—provided that the transformation matrix is of full rank (rather than triangular), a point previously highlighted by van Dyk (2000) as well as by Foulley and van Dyk (2000).

Finally, as EM is imbedded into “minorisation-maximisation” (MM), Zhou et al (2019) derived an algorithm for estimating variance components for the multivariate linear mixed models showing that MM can be very competitive as compared to EM, even faster for more than two components and can be extended to other types such as GLIM and NLMM (McCullogh et al, 2008).

Finally, it should be noted that the scope of the EM algorithm extends well beyond the framework presented here. First, owing to the Monte-Carlo introduction at the E step, it enables to handle generalized and nonlinear mixed models as e.g. for probit models (Meza et al, 2009), grow curve models (Meza et al, 2007) and PKPD models (Comets,2010) and also in the case of different kinds of missing pattern in conjunction or not with multiple imputation (Molenberghs and Verbeke, 2005; Molenberghs and Fitzmaurice, 2009). Notice also the use of the PX-EM concept within a Bayesian framework in structural equation models to overcome identifiability issues (Demeyer et al., 2012). Many modeling contexts involve latent structures that facilitate maximum likelihood inference via the EM algorithm. A particularly relevant application concerns hidden Markov models, which are used, for instance, in the analysis of biological sequences such as DNA. In these models, the sequence of hidden states accounts for the underlying heterogeneity of the data. The excessively high number of parameters and the complexity of calculating the likelihood make direct maximization impossible. Although various approaches exist to circumvent these difficulties, the EM algorithm remains the simplest and most efficient method to implement (Nicolas et al., 2002).

## ACKNOWLEDGMENTS

I would like to thank everyone with whom I have worked on this subject—Daniel Gianola, Florence Jaffrézic, Christèle Robert-Granié, Magali San Cristobal, Vincent Ducrocq, Caroline Thaon, Séverine Demeyer, Guillemette Marot, Andrea Rau, as well as Richard Quaas, David van Dyk and Cristian Meza along with the students at the ENSAI-Rennes and the members of the Monolix, and Applibugs groups. Through our many discussions, they helped me gain a deeper understanding of the various subtleties of the EM algorithm.

I am particularly grateful to Gilles Celeux and Henri Caussinus for carefully reviewing an early draft of the manuscript and providing expert comments and suggestions. Their input led to the 2002 publication in French in the “Journal de la Société Française de Statistique” 143, 57-109 from which this updated English version is derived.

APPENDIX IV-A

# Score and Hessian: basic results

## 1. First derivative

From the definition of the logarithmic derivative, it follows

$$\frac{\partial \ln \mathrm{g}(\mathbf{y} \mid \boldsymbol{\phi})}{\partial \boldsymbol{\phi}} = \frac{\partial \mathrm{g}(\mathbf{y} \mid \boldsymbol{\phi})}{\partial \boldsymbol{\phi}} \frac{1}{\mathrm{g}(\mathbf{y} \mid \boldsymbol{\phi})} \tag{IV-A.1}$$

However, the marginal density corresponds to

$$\mathrm{g}(\mathbf{y} \mid \boldsymbol{\phi}) = \int \mathrm{f}(\mathbf{y}, z \mid \boldsymbol{\phi}) \mathrm{d}\mathbf{z},$$

hence its derivative

$$\frac{\partial \mathrm{g}(\mathbf{y} \mid \boldsymbol{\phi})}{\partial \boldsymbol{\phi}} = \int \frac{\partial \mathrm{f}(\mathbf{y}, z \mid \boldsymbol{\phi})}{\partial \boldsymbol{\phi}} \mathrm{d}\mathbf{z} \tag{IV-A.2}$$

The term under the summation sign can again be developed as a logarithmic derivative in

$$\frac{\partial \mathrm{f}(\mathbf{y}, \mathbf{z} \mid \boldsymbol{\phi})}{\partial \boldsymbol{\phi}} = \frac{\partial \ln \mathrm{f}(\mathbf{y}, \mathbf{z} \mid \boldsymbol{\phi})}{\partial \boldsymbol{\phi}} \mathrm{f}(\mathbf{y}, \mathbf{z} \mid \boldsymbol{\phi}) \tag{IV-A.3}$$

by also explicitly defining the joint density as a function of the marginal and conditional densities,

$$\mathrm{f}(\mathbf{y}, \mathbf{z} \mid \boldsymbol{\phi}) = \mathrm{g}(\mathbf{y} \mid \boldsymbol{\phi}) \mathrm{h}(\mathbf{z} \mid \mathbf{y}, \boldsymbol{\phi}) \tag{IV-A.4}$$

Substituting the expression from (IV-A.4) into (IV-A.3) and then this into (IV-A.2) and (IV-A.1), we obtain:

$$\frac{\partial \ln \mathrm{g}(\mathbf{y} \mid \boldsymbol{\phi})}{\partial \boldsymbol{\phi}} = \frac{1}{\mathrm{g}(\mathbf{y} \mid \boldsymbol{\phi})} \int \frac{\partial \ln \mathrm{f}(\mathbf{y}, \mathbf{z} \mid \boldsymbol{\phi})}{\partial \boldsymbol{\phi}} \mathrm{g}(\mathbf{y} \mid \boldsymbol{\phi}) \mathrm{h}(\mathbf{z} \mid \mathbf{y}, \boldsymbol{\phi}) \mathrm{d}\mathbf{z},$$

either after simplification,

$$\frac{\partial \ln \mathrm{g}(\mathbf{y} \mid \boldsymbol{\phi})}{\partial \boldsymbol{\phi}} = \int \frac{\partial \ln \mathrm{f}(\mathbf{y}, \mathbf{z} \mid \boldsymbol{\phi})}{\partial \boldsymbol{\phi}} \mathrm{h}(\mathbf{z} \mid \mathbf{y}, \boldsymbol{\phi}) \mathrm{d}\mathbf{z} \tag{IV-A.5}$$

or,

$$\boxed{\frac{\partial \ln \mathrm{g}(\mathbf{y} \mid \boldsymbol{\phi})}{\partial \boldsymbol{\phi}} = \mathrm{E}_c \left[ \frac{\partial \ln \mathrm{f}(\mathbf{y}, \mathbf{z} \mid \boldsymbol{\phi})}{\partial \boldsymbol{\phi}} \right]} \tag{IV-A.6}$$

the expected value $\mathrm{E}_C(.)$ being taken with respect to the density of $\mathbf{z} \mid \mathbf{y}, \boldsymbol{\phi}$

## 2. Second derivative

Deriving the previous expression (IV-A.5) again, we get:

$$\begin{aligned} \frac{\partial^2 \ln \mathrm{g}(\mathbf{y} \mid \boldsymbol{\phi})}{\partial \boldsymbol{\phi} \partial \boldsymbol{\phi}'} = & \int \frac{\partial^2 \ln \mathrm{f}(\mathbf{y}, \mathbf{z} \mid \boldsymbol{\phi})}{\partial \boldsymbol{\phi} \partial \boldsymbol{\phi}'} \mathrm{h}(\mathbf{z} \mid \mathbf{y}, \boldsymbol{\phi}) \mathrm{d}\mathbf{z} \\ & + \int \frac{\partial \ln \mathrm{f}(\mathbf{y}, \mathbf{z} \mid \boldsymbol{\phi})}{\partial \boldsymbol{\phi}} \frac{\partial \ln \mathrm{h}(\mathbf{z} \mid \mathbf{y}, \boldsymbol{\phi})}{\partial \boldsymbol{\phi}'} \mathrm{h}(\mathbf{z} \mid \mathbf{y}, \boldsymbol{\phi}) \mathrm{d}\mathbf{z} \end{aligned} \tag{IV-A.7}$$

However, from the expression of $\mathrm{h}(\mathbf{z}\,|\,\mathbf{y},\boldsymbol{\phi})$,

$$\frac{\partial \ln \mathrm{h}(\mathbf{z}\,|\,\mathbf{y},\boldsymbol{\phi})}{\partial \boldsymbol{\phi}} = \frac{\partial \ln \mathrm{f}(\mathbf{y},\mathbf{z}\,|\,\boldsymbol{\phi})}{\partial \boldsymbol{\phi}} - \frac{\partial \ln \mathrm{g}(\mathbf{y}\,|\,\boldsymbol{\phi})}{\partial \boldsymbol{\phi}}.$$

Substituting into (IV-A.7), we get

$$\begin{aligned}
\frac{\partial^2 \ln \mathrm{g}(\mathbf{y}\,|\,\boldsymbol{\phi})}{\partial \boldsymbol{\phi} \partial \boldsymbol{\phi}'} = {} & \mathrm{E}_C\left[\frac{\partial^2 \ln \mathrm{f}(\mathbf{y},\mathbf{z}\,|\,\boldsymbol{\phi})}{\partial \boldsymbol{\phi} \partial \boldsymbol{\phi}'}\right] + \mathrm{E}_C\left[\frac{\partial \ln \mathrm{f}(\mathbf{y},\mathbf{z}\,|\,\boldsymbol{\phi})}{\partial \boldsymbol{\phi}}\right]\left[\frac{\partial \ln \mathrm{f}(\mathbf{y},\mathbf{z}\,|\,\boldsymbol{\phi})}{\partial \boldsymbol{\phi}'}\right] \\
& - \frac{\partial \ln \mathrm{g}(\mathbf{y}\,|\,\boldsymbol{\phi})}{\partial \boldsymbol{\phi}} \int \frac{\partial \ln \mathrm{f}(\mathbf{y},\mathbf{z}\,|\,\boldsymbol{\phi})}{\partial \boldsymbol{\phi}'} \mathrm{h}(\mathbf{z}\,|\,\mathbf{y},\boldsymbol{\phi})\,\mathrm{d}\mathbf{z}
\end{aligned}$$

and regarding (IV-A.5 and 6):

$$\boxed{\frac{\partial^2 \ln \mathrm{g}(\mathbf{y}\,|\,\boldsymbol{\phi})}{\partial \boldsymbol{\phi} \partial \boldsymbol{\phi}'} = \mathrm{E}_C\left[\frac{\partial^2 \ln \mathrm{f}(\mathbf{y},\mathbf{z}\,|\,\boldsymbol{\phi})}{\partial \boldsymbol{\phi} \partial \boldsymbol{\phi}'}\right] + \mathrm{Var}_C\left[\frac{\partial \ln \mathrm{f}(\mathbf{y},\mathbf{z}\,|\,\boldsymbol{\phi})}{\partial \boldsymbol{\phi}}\right]} \tag{IV-A.8}$$

APPENDIX IV-B

# Elements of the expression of residual variance in EM

**1. Demonstration of** $$\boxed{\left(\mathbf{y}-\mathbf{T}\hat{\boldsymbol{\theta}}\right)'\left(\mathbf{y}-\mathbf{T}\hat{\boldsymbol{\theta}}\right)=\mathbf{y}'\mathbf{y}-\hat{\boldsymbol{\theta}}'\mathbf{T}'\mathbf{y}-\lambda\hat{\mathbf{u}}'\hat{\mathbf{u}}}, \qquad \text{(IV-B.1)}$$

Let's start with the equations of the mixed model in their condensed form.

$$\left(\mathbf{T}'\mathbf{T}+\boldsymbol{\Lambda}\right)\hat{\boldsymbol{\theta}}=\mathbf{T}'\mathbf{y} \qquad \text{(IV-B.2)}$$

where $\mathbf{T}=\left(\mathbf{X},\mathbf{Z}\right)$, $\boldsymbol{\theta}=\left(\boldsymbol{\beta}',\mathbf{u}'\right)'$ and $\boldsymbol{\Lambda}=\begin{pmatrix}\mathbf{0} & \mathbf{0}\\ \mathbf{0} & \lambda\mathbf{I}_q\end{pmatrix}$

Multiplying the system (IV-B.2) on the left by $\hat{\boldsymbol{\theta}}'$, we get:

$$\hat{\boldsymbol{\theta}}'\left(\mathbf{T}'\mathbf{T}+\boldsymbol{\Lambda}\right)\hat{\boldsymbol{\theta}}=\hat{\boldsymbol{\theta}}'\mathbf{T}'\mathbf{y}$$

By introducing this equality into $\left(\mathbf{y}-\mathbf{T}\hat{\boldsymbol{\theta}}\right)'\left(\mathbf{y}-\mathbf{T}\hat{\boldsymbol{\theta}}\right)=\mathbf{y}'\mathbf{y}-2\hat{\boldsymbol{\theta}}'\mathbf{T}'\mathbf{y}+\hat{\boldsymbol{\theta}}'\mathbf{T}'\mathbf{T}\hat{\boldsymbol{\theta}}$, we obtain:

$$\left(\mathbf{y}-\mathbf{T}\hat{\boldsymbol{\theta}}\right)'\left(\mathbf{y}-\mathbf{T}\hat{\boldsymbol{\theta}}\right)=\mathbf{y}'\mathbf{y}-\hat{\boldsymbol{\theta}}'\mathbf{T}'\mathbf{y}-\hat{\boldsymbol{\theta}}'\boldsymbol{\Lambda}\hat{\boldsymbol{\theta}}$$

and this, combined with the fact that $\hat{\boldsymbol{\theta}}'\boldsymbol{\Lambda}\hat{\boldsymbol{\theta}}=\lambda\hat{\mathbf{u}}'\hat{\mathbf{u}}$, establishes the demonstration of (IV-B.1).

**2. Demonstration of** $$\boxed{\text{tr}\left(\mathbf{C}\mathbf{T}'\mathbf{T}\right)=\text{rang}(\mathbf{X})+q-\lambda\,\text{tr}\left(\mathbf{C}_{uu}\right)} \qquad \text{(IV-B.3)}$$

The matrix $\mathbf{C}$ satisfies, by definition, the following relationship:

$$\mathbf{C}\left(\mathbf{T}'\mathbf{T}+\boldsymbol{\Lambda}\right)=\mathbf{I}_{p+q}$$

To simplify the notation, we assume that $\mathbf{X}_{(N \text{ x } p)}$ is of full rank.

Under these conditions,

$$\mathbf{C}\mathbf{T}'\mathbf{T}=\mathbf{I}_{p+q}-\mathbf{C}\boldsymbol{\Lambda}$$

and, letting $\mathbf{C}=\begin{bmatrix}\mathbf{C}_{\beta\beta} & \mathbf{C}_{\beta u}\\ \mathbf{C}_{u\beta} & \mathbf{C}_{uu}\end{bmatrix}$,

$$\text{tr}\left(\mathbf{C}\mathbf{T}'\mathbf{T}\right)=p+q-\lambda\,\text{tr}\left(\mathbf{C}_{uu}\right)\text{QED}$$

APPENDIX IV-C

# Heterogeneous variances: derivatives occurring in phase M

The function Q to be maximized has the following form:

$$\mathrm{Q}\left(\boldsymbol{\phi};\boldsymbol{\phi}^{[t]}\right) = -½\left[N\ln 2\pi + \sum_{i=1}^{I} n_i \ln\sigma_{0,i}^2 + \sum_{i=1}^{I} \mathrm{E}_c\left(\mathbf{e}_i^{'}\mathbf{e}_i\right)/\sigma_{0,i}^2\right] \quad \text{(IV-C.1)}$$

With $\ln\sigma_{1,i}^2 = \mathbf{p}_i^{'}\boldsymbol{\delta}$ (IV-C.2)

$\ln\tau_i = \mathbf{h}_i^{'}\boldsymbol{\lambda}$ (IV-C.3)

And $\mathbf{e}_i = \mathbf{y}_i - \mathbf{X}_i\boldsymbol{\beta} - \tau_i\sigma_{0,i}\mathbf{Z}_i\mathbf{u}^{*}$ (IV-C.4)

## 1.First derivative with respect to $\boldsymbol{\delta}$

Applying the derivatives of chain functions leads to:

$$\frac{\partial \mathrm{Q}}{\partial\boldsymbol{\delta}} = \sum_{i=1}^{I} \frac{\partial \mathrm{Q}}{\partial\ln\sigma_{0,i}^2}\frac{\partial\ln\sigma_{0,i}^2}{\partial\boldsymbol{\delta}}$$

$$\frac{\partial \mathrm{Q}}{\partial\ln\sigma_{0,i}^2} = \sigma_{0,i}^2\frac{\partial \mathrm{Q}}{\partial\sigma_{0,i}^2}$$

$$\frac{\partial\ln\sigma_{0,i}^2}{\partial\boldsymbol{\delta}} = \mathbf{p}_i$$

either

$$\frac{\partial \mathrm{Q}}{\partial\sigma_{0,i}^2} = -\frac{1}{2}\left[\frac{n_i}{\sigma_{0,i}^2} - \frac{\mathrm{E}_c\left(\mathbf{e}_i^{'}\mathbf{e}_i\right)}{\sigma_{0,i}^4} + \frac{1}{\sigma_{0,i}^2}\frac{\partial\,\mathrm{E}_c\left(\mathbf{e}_i^{'}\mathbf{e}_i\right)}{\partial\sigma_{0,i}^2}\right],$$

$$\frac{\partial\,\mathrm{E}_c\left(\mathbf{e}_i^{'}\mathbf{e}_i\right)}{\partial\sigma_{0,i}^2} = \frac{\partial\sigma_{0,i}}{\partial\sigma_{0,i}^2}\frac{\partial\,\mathrm{E}_c\left(\mathbf{e}_i^{'}\mathbf{e}_i\right)}{\partial\sigma_{0,i}} = \frac{1}{2\sigma_{0,i}}2\,\mathrm{E}_c\left[\left(\frac{\partial\mathbf{e}_i^{'}}{\partial\sigma_{0,i}}\right)\mathbf{e}_i\right]$$

And $\dfrac{\partial\mathbf{e}_i}{\partial\sigma_{0,i}} = -\tau_i\mathbf{Z}_i\mathbf{u}^{*}$

Hence $\dfrac{\partial \mathrm{Q}}{\partial\sigma_{0,i}^2} = -\dfrac{1}{2}\left[\dfrac{n_i}{\sigma_{0,i}^2} - \dfrac{\mathrm{E}_c\left(\mathbf{e}_i^{'}\mathbf{e}_i\right)}{\sigma_{0,i}^4} - \tau_i\dfrac{\mathrm{E}_c\left(\mathbf{u}^{*'}\mathbf{Z}_i^{'}\mathbf{e}_i\right)}{\sigma_{0,i}^3}\right].$

Let be $v_{\delta,i} = \dfrac{\partial \mathrm{Q}}{\partial\ln\sigma_{0,i}^2}$ such that $\dfrac{\partial \mathrm{Q}}{\partial\boldsymbol{\delta}} = \sum_{i=1}^{I} v_{\delta,i}\mathbf{p}_i = \mathbf{P}'\mathbf{v}_{\delta}$, the term $v_{\delta,i}$ is expressed as:

$$\boxed{v_{\delta,i} = \frac{1}{2}\left[\frac{\mathrm{E}_c\left(\mathbf{y}_i - \mathbf{X}_i\boldsymbol{\beta}\right)'\mathbf{e}_i}{\sigma_{0,i}^2} - n_i\right]} \qquad \text{(IV-C.5)}$$

### 2.First derivative with respect $\boldsymbol{\lambda}$ to

Following the same approach as before, we have:

$$\frac{\partial \mathrm{Q}}{\partial \boldsymbol{\lambda}} = \sum\nolimits_{i=1}^{I} \frac{1}{\sigma_{0,i}^2} \frac{\partial\, \mathrm{E}_c\left(\mathbf{e}_i^{'}\mathbf{e}_i\right)}{\partial \tau_i} \frac{\partial \tau_i}{\partial \ln \tau_i} \frac{\partial \ln \tau_i}{\partial \boldsymbol{\lambda}},$$

with

$$\frac{\partial\, \mathrm{E}_c\left(\mathbf{e}_i^{'}\mathbf{e}_i\right)}{\partial \tau_i} = 2\,\mathrm{E}_c\left[\left(\frac{\partial \mathbf{e}_i^{'}}{\partial \tau_i}\right)\mathbf{e}_i\right],$$

$$\frac{\partial \mathbf{e}_i}{\partial \tau_i} = -\sigma_{0,i}\mathbf{Z}_i\mathbf{u}^{*}$$

$$\frac{\partial \tau_i}{\partial \ln \tau_i} = \tau_i,$$

And $\dfrac{\partial \ln \tau_i}{\partial \boldsymbol{\lambda}} = \mathbf{h}_i$.

Hence $\dfrac{\partial \mathrm{Q}}{\partial \boldsymbol{\lambda}} = \sum\nolimits_{i=1}^{I} v_{\lambda,i}\mathbf{h}_i = \mathbf{H}'\mathbf{v}_{\lambda}$,

With $\boxed{v_{\lambda,i} = \dfrac{\tau_i}{\sigma_{0,i}}\mathrm{E}_c\left(\mathbf{u}^{*'}\mathbf{Z}_i^{'}\mathbf{e}_i\right)}$ (IV-C.6)

### 3. Second derivative with respect to $\boldsymbol{\delta}$

Let's ask $-\dfrac{\partial^2 \mathrm{Q}}{\partial \boldsymbol{\delta} \partial \boldsymbol{\delta}'} = \sum\nolimits_{i=1}^{I} w_{\delta\delta,ii}\mathbf{p}_i\mathbf{p}_i^{'} = \mathbf{P}'\mathbf{W}_{\delta\delta}\mathbf{P}$,

Or $w_{\delta\delta,ii} = -\dfrac{\partial v_{\delta,i}}{\partial \ln \sigma_{0,i}^2} = -\sigma_{0,i}^2 \dfrac{\partial v_{\delta,i}}{\partial \sigma_{0,i}^2}$.

$$\frac{\partial v_{\delta,i}}{\partial \sigma_{0,i}^2} = -\frac{1}{2\sigma_{0,i}^4}\mathrm{E}_c\left[\left(\mathbf{y}_i - \mathbf{X}_i\boldsymbol{\beta}\right)'\mathbf{e}_i\right] + \frac{1}{2\sigma_{0,i}^2}\frac{\partial\, \mathrm{E}_c\left[\left(\mathbf{y}_i - \mathbf{X}_i\boldsymbol{\beta}\right)'\mathbf{e}_i\right]}{\partial \sigma_{0,i}^2},$$

$$\frac{\partial\left[\mathrm{E}_c\left(\mathbf{y}_i - \mathbf{X}_i\boldsymbol{\beta}\right)'\mathbf{e}_i\right]}{\partial \sigma_{0,i}^2} = \frac{1}{2\sigma_{0,i}}\mathrm{E}_c\left[\left(\mathbf{y}_i - \mathbf{X}_i\boldsymbol{\beta}\right)'\frac{\partial \mathbf{e}_i}{\partial \sigma_{0,i}}\right] = -\frac{\tau_i}{2\sigma_{0,i}}\mathrm{E}_c\left[\left(\mathbf{y}_i - \mathbf{X}_i\boldsymbol{\beta}\right)'\mathbf{Z}_i\mathbf{u}^{*}\right],$$

and

$$\frac{\mathrm{E}_c\left[(\mathbf{y}_i-\mathbf{X}_i\boldsymbol{\beta})'\mathbf{e}_i\right]}{\sigma_{0,i}^2}=\frac{1}{\sigma_{0,i}^2}\mathrm{E}_c\left[(\mathbf{y}_i-\mathbf{X}_i\boldsymbol{\beta})'(\mathbf{y}_i-\mathbf{X}_i\boldsymbol{\beta})\right]-\frac{\tau_i}{\sigma_{0,i}}\mathrm{E}_c\left[(\mathbf{y}_i-\mathbf{X}_i\boldsymbol{\beta})'\mathbf{Z}_i\mathbf{u}^*\right],$$

hence

$$\boxed{w_{\delta\delta,ii}=\frac{1}{2\sigma_{0,i}^2}\left\{\mathrm{E}_c\left[(\mathbf{y}_i-\mathbf{X}_i\boldsymbol{\beta})'(\mathbf{y}_i-\mathbf{X}_i\boldsymbol{\beta})\right]-\frac{\tau_i\sigma_{0,i}}{2}\mathrm{E}_c\left[(\mathbf{y}_i-\mathbf{X}_i\boldsymbol{\beta})'\mathbf{Z}_i\mathbf{u}^*\right]\right\}} \quad \text{( IV-C.7)}$$

### 4. Second derivative with respect to $\boldsymbol{\lambda}$

In the same way,

$$-\frac{\partial^2 \mathrm{Q}}{\partial\boldsymbol{\lambda}\partial\boldsymbol{\lambda}'}=\sum\nolimits_{i=1}^{I}w_{\lambda\lambda,ii}\mathbf{h}_i\mathbf{h}_i^{'}=\mathbf{H}'\mathbf{W}_{\lambda\lambda}\mathbf{H}$$

Or

$$w_{\lambda\lambda,ii}=-\frac{\partial v_{\delta,i}}{\partial\ln\tau_i}=-\tau_i\frac{\partial v_{\delta,i}}{\partial\tau_i},$$

$$\begin{aligned}
\frac{\partial v_{\delta,i}}{\partial\tau_i}&=\frac{\mathrm{E}_c\left(\mathbf{u}^{*'}\mathbf{Z}_i^{'}\mathbf{e}_i\right)}{\sigma_{0,i}}+\frac{\tau_i}{\sigma_{0,i}}\mathrm{E}_c\left[\mathbf{u}^{*'}\mathbf{Z}_i^{'}\left(\frac{\partial\mathbf{e}_i}{\partial\tau_i}\right)\right]\\
&=\frac{1}{\sigma_{0,i}}\left\{\mathrm{E}_c\left[\mathbf{u}^{*'}\mathbf{Z}_i^{'}(\mathbf{y}_i-\mathbf{X}_i\boldsymbol{\beta})-\tau_i\sigma_{0,i}\mathrm{E}_c\left(\mathbf{u}^{*'}\mathbf{Z}_i^{'}\mathbf{Z}_i\mathbf{u}^*\right)\right]-\right\}-\tau_i\mathrm{E}_c\left(\mathbf{u}^{*'}\mathbf{Z}_i^{'}\mathbf{Z}_i\mathbf{u}^*\right)
\end{aligned}$$

hence

$$\boxed{w_{\lambda\lambda,ii}=\tau_i\left\{2\tau_i\mathrm{E}_c\left(\mathbf{u}^{*'}\mathbf{Z}_i^{'}\mathbf{Z}_i\mathbf{u}^*\right)-\frac{1}{\sigma_{0,i}}\mathrm{E}_c\left[\mathbf{u}^{*'}\mathbf{Z}_i^{'}(\mathbf{y}_i-\mathbf{X}_i\boldsymbol{\beta})\right]\right\}} \qquad \text{(IV-C.8)}$$

### 5.Second derivative crossed $\boldsymbol{\delta}-\boldsymbol{\lambda}$

Letting $-\dfrac{\partial^2 \mathrm{Q}}{\partial\boldsymbol{\delta}\partial\boldsymbol{\lambda}'}=\sum\nolimits_{i=1}^{I}w_{\delta\lambda,ii}\mathbf{p}_i\mathbf{h}_i^{'}=\mathbf{P}'\mathbf{W}_{\delta\lambda}\mathbf{H}$,

with

$$w_{\delta\lambda,ii}=-\frac{\partial v_{\delta,i}}{\partial\ln\tau_i}=-\tau_i\frac{\partial v_{\delta,i}}{\partial\tau_i},$$

$$\frac{\partial v_{\delta,i}}{\partial\tau_i}=\frac{1}{2\sigma_{0,i}^2}\mathrm{E}_c\left[(\mathbf{y}_i-\mathbf{X}_i\boldsymbol{\beta})'\left(\frac{\partial\mathbf{e}_i}{\partial\tau_i}\right)\right]$$

As $\dfrac{\partial\mathbf{e}_i}{\partial\tau_i}=-\sigma_{0,i}\mathbf{Z}_i\mathbf{u}^*$,

$$w_{\delta\lambda,ii} = -\tau_i \,\mathrm{x}\, \frac{1}{2\sigma_{0,i}^2} \,\mathrm{x} -\sigma_{0,i}\, \mathrm{E}_c\left[\left(\mathbf{y}_i - \mathbf{X}_i\boldsymbol{\beta}\right)'\mathbf{Z}_i\mathbf{u}^*\right]$$

$$\boxed{w_{\delta\lambda,ii} = \frac{\tau_i}{2\sigma_{0,i}} \mathrm{E}_c\left[\left(\mathbf{y}_i - \mathbf{X}_i\boldsymbol{\beta}\right)'\mathbf{Z}_i\mathbf{u}^*\right]} \qquad \text{(IV-C.9)}$$

The symmetry property of derivatives is easily verified, that is

$$-\frac{\partial^2 \mathrm{Q}}{\partial\boldsymbol{\lambda}\partial\boldsymbol{\delta}'} = \sum\nolimits_{i=1}^{I} w_{\lambda\delta,ii}\mathbf{h}_i\mathbf{p}_i' = \mathbf{H}'\mathbf{W}_{\lambda\delta}\mathbf{P} = \left(\mathbf{P}'\mathbf{W}_{\delta\lambda}\mathbf{H}\right)' \text{ with } \mathbf{W}_{\delta\lambda} = \mathbf{W}_{\lambda\delta}$$

**6.** Expectations of second derivatives

Either to be made explicit $\tilde{w}_{\delta\delta,ii} = \mathrm{E}\left(w_{\delta\delta,ii}\right)$, $\tilde{w}_{\alpha\delta,ii} = \mathrm{E}\left(w_{\alpha\delta,ii}\right)$ and $\tilde{w}_{\alpha\alpha,ii} = \mathrm{E}\left(w_{\alpha\alpha,ii}\right)$.

By definition

$$\mathrm{E}_{\mathbf{y}}\left\{\mathrm{E}\left[\left(\mathbf{y}_i - \mathbf{X}_i\boldsymbol{\beta}\right)'\mathbf{e}_i\right] | \mathbf{y}, \boldsymbol{\phi}\right\} = \mathrm{E}\left[\left(\mathbf{y}_i - \mathbf{X}_i\boldsymbol{\beta}\right)'\mathbf{e}_i\right].$$

Since $\mathbf{u}^*$ and $\mathbf{e}_i$ are not correlated,

$$\mathrm{E}\left[\left(\mathbf{y}_i - \mathbf{X}_i\boldsymbol{\beta}\right)'\mathbf{e}_i\right] = \mathrm{E}\left(\mathbf{e}_i'\mathbf{e}_i\right) = n_i\sigma_{0,i}^2.$$

Likewise, $\mathrm{E}\left[\left(\mathbf{y}_i - \mathbf{X}_i\boldsymbol{\beta}\right)'\mathbf{Z}_i\mathbf{u}^*\right] = \tau_i\sigma_{0,i}\,\mathrm{E}\left(\mathbf{u}^{*\prime}\mathbf{Z}_i'\mathbf{Z}_i\mathbf{u}^*\right) = \tau_i\sigma_{0,i}\,\mathrm{tr}\left(\mathbf{Z}_i'\mathbf{Z}_i\mathbf{A}\right)$.

Under these conditions, $\tilde{w}_{\delta\delta,ii}$ it is reduced to

$$\tilde{w}_{\delta\delta,ii} = ½\left[n_i + \tau_i^2\,\mathrm{tr}\left(\mathbf{Z}_i'\mathbf{Z}_i\mathbf{A}\right)/2\right].$$

Similarly: $\tilde{w}_{\delta\lambda,ii} = ½\tau_i^2\,\mathrm{tr}\left(\mathbf{Z}_i'\mathbf{Z}_i\mathbf{A}\right)$ and $\tilde{w}_{\lambda\lambda,ii} = \tau_i^2\,\mathrm{tr}\left(\mathbf{Z}_i'\mathbf{Z}_i\mathbf{A}\right)$.